\documentclass[11pt]{article}
\usepackage[margin=1in]{geometry}
\usepackage{amsmath,amssymb,amsthm}
\usepackage{graphicx}
\usepackage{array}
\usepackage{enumitem}
\usepackage{color}
\usepackage{cite}
\usepackage{hyperref}
\usepackage{authblk}
\usepackage[section]{placeins}
\newcommand{\doubleangle}[1]{\langle\kern-0.2em\langle #1 \rangle\kern-0.2em\rangle}
\newcommand{\pv}{\mbox{;}\,}% separator between space and time arguments

\newtheorem{theorem}{Theorem}
\newtheorem{proposition}{Proposition}
\newtheorem{corollary}{Corollary}
\newtheorem{lemma}{Lemma}

\newtheorem{result}{Result}
\newenvironment{summary}%
  {\par\medskip\noindent\textit{Summary.}\ \ignorespaces}%
  {\par\smallskip\centerline{\rule{0.3\linewidth}{0.4pt}}\par\medskip}
\newenvironment{inwords}%
  {\par\smallskip\noindent\textit{Physical content.}\ \ignorespaces}%
  {\par\smallskip}

\begin{document}

\title{Waiting-time tails and the long-lag memory kernel of renewal-driven
systems}

\author[1]{M.~Bianucci\thanks{Corresponding author. E-mail: marco.bianucci@cnr.it}}
\affil[1]{Istituto di Scienze Marine, Consiglio Nazionale delle Ricerche (ISMAR--CNR), 19032 Lerici (SP), Italy}
\author[2]{R.~Mannella}
\affil[2]{Dipartimento di Fisica, Universit\`a di Pisa, Largo B.~Pontecorvo 3, 56127 Pisa, Italy}
\date{}
\maketitle

\begin{abstract}
The master equation of a system driven linearly by a zero-mean stochastic
forcing has a memory kernel whose coefficients are the totally time-ordered
cumulants of the forcing. For intermittent forcing with independent
amplitudes and durations, these cumulants separate exactly into Boolean
cumulants of the jump law and renewal weights, and for power-law waiting times
they are known to cross over at long lags to the moments of the jump law. We
ask which property of the waiting-time law governs the crossover, and which
closure of the kernel a slow dynamics requires. At fourth order one index of
the renewal process decides both: its long-lag limit the first, its average
over lags the second. An exact identity expresses this index through
histories in which two epochs tile the observation span, and a residual-time
representation extends it to all orders. Stretched-exponential waiting times,
although their correlation time is finite, cross over at all orders;
exponential tails, including phase-type laws, return to the Boolean structure
when the renewal process relaxes faster than a long epoch ends, and need not
have a limit otherwise. The crossover is thus a signature of heavy tails, not
of long memory. For slow dynamics and a finite fourth moment of the waiting
time, the averaged index, an explicit combination of its first four moments,
decides whether the moment-weighted or the Boolean kernel is the better
closure, as an exactly solvable model confirms. The two criteria differ: a
stretched exponential can cross over while the Boolean closure remains
preferable.
\end{abstract}


%% ---------------------------------------------------------------------
\section{Introduction\label{sec:intro}}
%% ---------------------------------------------------------------------

Many systems are driven by intermittent forcing, which remains approximately
constant over a random time interval and then switches abruptly to a new
value: the velocity of a L\'evy walk~\cite{swkPRL58,zdkRMP87}, the state of a
blinking nanoscale emitter~\cite{kfhgJCP112,shbPT62}, the phases of an
intermittent flow~\cite{pmCMP74,mJP41}, or episodic atmospheric forcing such
as the westerly wind bursts that act on the El Ni\~no--Southern
Oscillation~\cite{eytJC18,jltzGRL34}. A minimal model of such forcing is a
renewal step process $\xi[t]$: at each renewal an amplitude $\xi$ is drawn
from a jump law $p(\xi)$ and held for a waiting time $\theta$ drawn from a
density $\psi(\theta)$; as in Paper~I, amplitude and duration are
independent in the main analysis, and Section~\ref{sec:discussion} indicates
how the results change when they are correlated. A variable $x$ driven by it
obeys
\begin{equation}
\dot x=-C(x)+\epsilon I(x)\xi[t],
\label{eq:SDE}
\end{equation}
and, as for any forcing that enters linearly, its probability density obeys
an exact master equation whose memory kernel has, as coefficients, the totally
time-ordered ($G$-) cumulants of the forcing~\cite{bbJSTAT4,bmCSF216}. The
renewal structure enters only through the form of these cumulants.

For exponential waiting times these coefficients are the Boolean cumulants
$b_n$ of the jump law, multiplied by the probability $P_1$ that one epoch
covers the observation span, and the kernel can be summed exactly: it is an
average of the kernels of the frozen flows, the deterministic flows at fixed
$\xi$, weighted by the Boolean L\'evy measure of the jump
law~\cite{bmCSF216}. In a previous work~\cite{bmP1} (Paper~I) we showed that,
for any waiting-time law and independent amplitudes and durations, the
coefficients separate exactly into Boolean cumulants of the jump law and
weights $D_\sigma$ that depend only on the renewal process. For power-law
waiting times, $\psi(\theta)\sim\theta^{-\mu}$ with $\mu>2$, the weights tend
to $P_1$ at long lags, the coefficients cross over from the Boolean cumulants
to the ordinary moments $m_n$ of the jump law, and the long-lag kernel becomes
an average of frozen-flow kernels weighted by $\xi^2p(\xi)$: over a long
memory interval the system has most likely felt a single value of the
forcing. For $2<\mu<3$, where the correlation time of the noise is infinite,
an exactly solvable model shows that a second-order closure then fails however
slow the dynamics, at a fixed ratio between coupling and damping.

Paper~I thus established the crossover, and the failure of the second-order
closure, for one class of waiting-time laws. It left two questions open, which
the present paper addresses. The first is structural: which property of the
waiting-time law produces the crossover, and for which laws it does not occur.
The second is dynamical: which closure of the kernel a slow resolved dynamics
requires when the correlation time is finite. The two questions are connected by one
object, the fourth-order index $\rho_4$ of the renewal process, which locates
the fourth-order coefficient of the kernel between its Boolean and its moment
value: its long-lag limit decides the first question, and its average over the
lags, with the weight that a slow dynamics applies, decides the second.

The first question concerns the mechanism behind the crossover, the
single-epoch, or single-big-jump, mechanism: a long span is more likely to be covered by one exceptional epoch
than by several ordinary ones. Paper~I used it only for regularly varying
tails. Which property of the waiting-time law does it actually require? There
are three natural candidates. The first is long memory, i.e.\ an infinite
correlation time, which singles out $\mu<3$ dynamically in Paper~I. The second
is a departure from the memoryless exponential law, for instance a decreasing
hazard rate, which makes long epochs more persistent. The third is a heavy,
or subexponential, tail~\cite{foss2013,embrechts1997}. Stretched exponentials,
$\Psi(\theta)\simeq e^{-(\theta/T)^\nu}$ with $0<\nu<1$, separate the first
candidate from the third: their correlation time and all their moments are
finite, but their tail is subexponential. For sums of such variables the
single-big-jump regime sets in only beyond a scale that grows with the number
of terms~\cite{bhARXIV2026}. Phase-type laws, in which an epoch ends after a
sequence of hidden Markovian steps, as for the dwell times of ion
channels~\cite{chPRSB211} and the turnover times of single
enzymes~\cite{kcmexJPCB109}, separate the second candidate from the third:
they can have a decreasing or an increasing hazard rate, but their tail is
always exponential.

The second question is not settled by the answer to the first. When the
correlation time is finite, every closure becomes exact as the resolved
dynamics slows down, and what matters is the leading correction: whether the
fourth-order term of the integrated kernel is better represented by the
Boolean kernel or by the moment-weighted one of Paper~I. A slow dynamics,
however, does not see the long-lag limit of the coefficients: it integrates
the kernel over all lags, up to the scale on which the crossover takes
place.

We show that the long-lag structure is selected by the tail, not by the
memory, and that, for slow dynamics, a single number decides which closure of
the kernel is the more accurate.
\begin{enumerate}[label=(\roman*)]
\item An exact identity, valid for every stationary renewal process, writes
the fourth-order deviation from the moment structure in terms of histories in
which two epochs tile the observation span. For waiting times with a
decreasing hazard rate it yields two-sided bounds and, for power laws, the
exact rate and prefactor of the crossover.
\item Stretched-exponential waiting times cross over to the moments at all
orders, at a rate set by the cheapest tiling of the span by two epochs, even
though their correlation time is finite.
\item Exponential tails rule out the crossover. They restore the Boolean
structure at all orders when the renewal process forgets a long epoch faster
than such an epoch ends, as for hyperexponential and hypoexponential laws, and
can leave the long-lag coefficients without a limit otherwise, as for very
regular waiting times.
\item For slow dynamics and a waiting time with a finite fourth moment, the
leading correction to the second-order closure depends on the waiting-time
law only through its first four moments: the fourth moment, divided by the
mean, sets its size, and the fourth-order index averaged with the weight
$\Delta^2P_1(\Delta)$ sets its form. This average equals an explicit
combination of the first four moments of the waiting time; it vanishes for
exponential waiting times and tends to one as the fourth moment of a power
law diverges.
It decides whether the frozen-flow kernel of Paper~I or the Boolean kernel is
the better closure, as an exactly solvable model confirms. The two criteria
do not coincide: a stretched exponential with $\nu=1/2$ crosses over to the
moments at long lags, and yet the Boolean kernel is the better closure for
slow dynamics.
\end{enumerate}
Items (i)--(iii) answer the first question and delimit the validity of the
crossover established in Paper~I; item (iv) answers the second, with a
criterion for the choice of the closure that the long-lag classification does
not provide.

The paper is organized as follows. Section~\ref{sec:setting} recalls the
setting and the results of Paper~I and of Ref.~\cite{bmCSF216} used here.
Section~\ref{sec:fourth} derives and analyses the fourth-order identity,
Section~\ref{sec:sexp} the all-order representation and stretched
exponentials, Section~\ref{sec:exptails} exponential tails, and
Section~\ref{sec:dynamics} the consequences for slow dynamics, with a test on
the LIMI/CAM model, a linear system with a linear multiplicative noise
interaction (LIMI), driven by correlated additive and multiplicative (CAM)
noise.
Section~\ref{sec:discussion} discusses the classification that emerges and
its extension to correlated amplitudes and durations, and
Section~\ref{sec:conclusions} summarizes it. Proofs are
collected in Appendix~\ref{app:proofs} and numerical methods in
Appendix~\ref{app:numerics}. As in Paper~I, statements that are proved are
called theorems, propositions, lemmas and corollaries; asymptotic statements
that are derived, but not proved in full, are called results and are followed
by a derivation.

%% ---------------------------------------------------------------------
\section{Setting and previous results\label{sec:setting}}
%% ---------------------------------------------------------------------

\begin{summary}
This section fixes the notation and recalls, without proof, the results of
Paper~I~\cite{bmP1} and of Ref.~\cite{bmCSF216} on which the present work
builds: the expansion of the memory kernel in $G$-cumulants, their exact
decomposition into Boolean cumulants of the jump law and renewal weights, the
fourth-order index, the crossover for regularly varying tails, the two
frozen-flow forms of the long-lag kernel, and the LIMI/CAM model.
\end{summary}

\subsection{Renewal step noise and the memory kernel}
Successive epochs carry independent and identically distributed
amplitude--duration pairs $(\xi_k,\theta_k)$, with amplitude and duration
independent within each epoch: the jump law $p(\xi)$ and the waiting-time
density $\psi(\theta)$ are arbitrary, $p$ may contain Dirac deltas, and
$\overline\xi=0$. Moments of the jump law are $m_k:=\overline{\xi^k}$, and
moments of the waiting time $\langle\theta^k\rangle$, with
$\tau:=\langle\theta\rangle<\infty$. We use the notation of Ref.~\cite{bblmCSF202}: the
survival probability is $\Psi(\theta)=\int_\theta^\infty\psi$, the renewal
density is $R(t)=\sum_{k\ge1}\psi_k(t)$, with $\psi_k$ the $k$-fold
convolution of $\psi$, and $\tilde R(t)=\delta(t)+R(t)$. Observation times are
ordered, $t_1\le\dots\le t_n$, with gaps $d_i:=t_{i+1}-t_i$ and span
$\Delta:=t_n-t_1$. We work in the stationary regime, in which the process
started in the remote past. The probability that no renewal occurs in an
interval of length $x$, i.e.\ that one epoch covers it, is then
\begin{equation}
P_1(x)=\frac1\tau\int_x^\infty\Psi(y)\,\mathrm dy ,
\label{eq:P1_stat}
\end{equation}
and the time from any instant to the next renewal has the forward-recurrence
density $f_e=\Psi/\tau=-P_1'$. The moments of $P_1$ are
\begin{equation}
M_k:=\int_0^\infty\Delta^kP_1(\Delta)\,\mathrm d\Delta
=\frac{\langle\theta^{k+2}\rangle}{(k+1)(k+2)\,\tau} ;
\label{eq:Mk}
\end{equation}
in particular $b_2M_0=m_2\langle\theta^2\rangle/(2\tau)$ is the integrated correlation function
of the noise, and $M_0$ is its correlation time.

The reference laws are the Pareto type~II (Lomax), or Manneville, density
\begin{equation}
\psi(\theta)=\frac{\mu-1}{T}\Big(\frac{T}{\theta+T}\Big)^{\mu},\qquad
\Psi(\theta)=\Big(\frac{T}{\theta+T}\Big)^{\mu-1},\qquad
\tau=\frac{T}{\mu-2},\qquad P_1(x)=\Big(\frac{T}{x+T}\Big)^{\mu-2},
\label{eq:manneville}
\end{equation}
for $\mu>2$, and the shifted Weibull, or stretched-exponential, density
\begin{equation}
\Psi(\theta)=\exp\big[1-(1+\theta/T)^\nu\big],\qquad
\psi(\theta)=\frac{\nu}{T}\Big(1+\frac{\theta}{T}\Big)^{\nu-1}\Psi(\theta),
\qquad \tau=\frac{eT}{\nu}\,\Gamma\big(1/\nu,1\big)
\quad(0<\nu<1),
\label{eq:weibull}
\end{equation}
which has a bounded density and all moments finite; $\Gamma(\cdot,\cdot)$ is
the upper incomplete gamma function. Both have a decreasing hazard rate
$\psi/\Psi$. Exponential tails are represented by the hyperexponential
density
$\psi(\theta)=p\Lambda_1e^{-\Lambda_1\theta}+(1-p)\Lambda_2e^{-\Lambda_2\theta}$,
with $p=0.1$, $\Lambda_1=0.1$ and $\Lambda_2=5$ (decreasing hazard rate), by
the hypoexponential density of the sum of two exponential times with rates
$1$ and $2$, and by Gamma densities of integer shape $k$ and unit mean,
$\hat\psi(s)=[k/(k+s)]^k$ (increasing hazard rate).

The density $\rho(x\pv t)$ of an ensemble driven by one realization of the
forcing obeys $\partial_t\rho=[\mathcal L_a+\epsilon\xi[t]\mathcal L_I]\rho$,
with $\mathcal L_a\rho=\partial_x(C\rho)$ and
$\mathcal L_I\rho=-\partial_x(I\rho)$. Its average $P(x\pv t)$ obeys, for any
zero-mean forcing and an initial density independent of it, the exact master
equation~\cite{bbJSTAT4,bmCSF216}
\begin{equation}
\partial_tP(x\pv t)=\mathcal L_aP(x\pv t)
+\int_{t_0}^t\mathcal G(t,u)\,P(x\pv u)\,\mathrm du ,
\label{eq:ME}
\end{equation}
whose kernel is, for stationary forcing,
\begin{align}
\mathcal G(\Delta)=\sum_{n\ge2}\epsilon^n
\int_{0<s_2<\cdots<s_{n-1}<\Delta}&
\doubleangle{\xi(0)\xi(s_2)\cdots\xi(s_{n-1})\xi(\Delta)}^{(G)}
\nonumber\\
&\times\mathcal L_Ie^{\mathcal L_a(\Delta-s_{n-1})}\mathcal L_I\cdots
e^{\mathcal L_as_2}\mathcal L_I\;\mathrm ds_2\cdots\mathrm ds_{n-1}.
\label{eq:kernel_G}
\end{align}
For $n=2$ there are no intermediate times, and the term is
$\epsilon^2\doubleangle{\xi(0)\xi(\Delta)}^{(G)}\mathcal L_Ie^{\mathcal L_a\Delta}\mathcal L_I$.
The $G$-cumulants are the Boolean joint cumulants of the time-ordered family
$\xi(t_1),\dots,\xi(t_n)$,
\begin{equation}
\doubleangle{\xi(t_1)\cdots\xi(t_n)}^{(G)}
=\sum_{\zeta\in\mathcal I(n)}(-1)^{|\zeta|-1}\prod_{Z\in\zeta}
\Big\langle\prod_{k\in Z}\xi(t_k)\Big\rangle ,
\label{eq:kappaG_def}
\end{equation}
where $\mathcal I(n)$ is the set of interval partitions of $\{1,\dots,n\}$
and $1_n$ the single-block partition~\cite{bbJSTAT4,bmCSF216}; the averages
are the correlation functions $C_n(t_1,\dots,t_n):=\langle\xi(t_1)\cdots\xi(t_n)\rangle$
of the noise. The Boolean
cumulants of the jump law, $b_n$, are the case of equal arguments,
$m_n=\sum_{\sigma\in\mathcal I(n)}\prod_{B\in\sigma}b_{|B|}$. For a law with
finite variance they are the moments of the Boolean L\'evy measure $\varrho$,
a non-negative generalized density of mass $b_2$:
$b_{n+2}=\int x^n\varrho(x)\,\mathrm dx$~\cite{bmCSF216}. For the symmetric
Bernoulli law $\xi=\pm a$, $\varrho=a^2\delta_0$, and for the uniform law on
$[-a,a]$, $\varrho(x)=2a/\{\ln^2[(a+x)/(a-x)]+\pi^2\}$ on $(-a,a)$.

\subsection{Exact decomposition and the fourth-order index}
For $\sigma\in\mathcal I(n)$, let $E_B$ be the event that no renewal occurs in
$[t_{\min B},t_{\max B}]$, for each block $B$ of $\sigma$, and $A_\sigma$ the
probability that all these events occur. Paper~I proved that, for any
waiting-time law and independent amplitudes and durations~\cite{bmP1},
\begin{equation}
\doubleangle{\xi(t_1)\cdots\xi(t_n)}^{(G)}
=\sum_{\sigma\in\mathcal I(n)}\Big[\prod_{B\in\sigma}b_{|B|}\Big]\,D_\sigma,
\qquad D_\sigma=b(\chi_1,\dots,\chi_p),
\label{eq:kappaG_general}
\end{equation}
where $\chi_k$ is the indicator of $E_{B_k}$ for the blocks
$B_1,\dots,B_p$ of $\sigma$ in increasing order, and $b(\cdot)$ is the Boolean
joint cumulant of the ordered indicators: $D_\sigma$ is the connected part of
the probability that no renewal falls inside any block. The jump law enters
only through the $b_k$, the renewal process only through the $D_\sigma$. Since
$\overline\xi=0$, only partitions without singleton blocks contribute, and
$D_{1_n}=P_1(\Delta)$. For Poissonian renewal the no-renewal events of
disjoint blocks are independent, $D_\sigma=0$ for $\sigma\ne1_n$, and the
$G$-cumulants reduce to $b_n\,e^{-\Delta/\tau}$; exponential waiting times
are the only ones with this property~\cite{bmP1}.

Normalized by the single-epoch probability, the $G$-cumulants define
effective coefficients and normalized weights,
\begin{equation}
c_n:=\frac{\doubleangle{\xi(t_1)\cdots\xi(t_n)}^{(G)}}{P_1(\Delta)}
=b_n+\sum_{\sigma\ne1_n}\Big[\prod_{B\in\sigma}b_{|B|}\Big]\,r_\sigma,
\qquad r_\sigma:=\frac{D_\sigma}{P_1(\Delta)} .
\label{eq:c_n}
\end{equation}
For Poissonian renewal $c_n=b_n$; if all the $r_\sigma$ equal one, $c_n=m_n$.
At fourth order the only singleton-free partition other than $1_4$ is
$\{12\}\{34\}$, and
\begin{equation}
c_4=b_4+b_2^2\,\rho_4,\qquad
\rho_4:=r_{\{12\}\{34\}}
=\frac{A_{\{12\}\{34\}}-P_1(d_1)\,P_1(d_3)}{P_1(\Delta)}
\label{eq:rho4}
\end{equation}
is a property of the renewal process alone: it is $0$ for the Boolean
structure and $1$ for the moment structure, and it is the waiting-time part of
the fourth-order coefficient of the memory kernel. In the stationary
regime~\cite{bmP1}
\begin{equation}
A_{\{12\}\{34\}}=P_1(\Delta)
+\int_{t_2}^{t_3}\!\mathrm du\,f_e(u-t_1)
\int_u^{t_3}\!\mathrm du'\,\tilde R(u'-u)\,\Psi(t_4-u'):
\label{eq:A1234}
\end{equation}
the first renewal after $t_1$ occurs at $u\in(t_2,t_3)$, the last renewal
before $t_3$ at $u'\ge u$, and the following waiting time exceeds $t_4-u'$.

\subsection{Regularly varying tails and the two long-lag kernels}
Paper~I proved that, for $\psi$ directly Riemann integrable and
$\Psi(\theta)=\theta^{-(\mu-1)}L(\theta)$ with $L$ slowly varying and $\mu>2$ (or $\mu=2$ with $\tau<\infty$), and with fixed
gap fractions $a_i:=d_i/\Delta$, every weight of a partition without
singleton blocks satisfies $D_\sigma=P_1(\Delta)[1+O(P_1(\Delta))]$, so that
$c_n=m_n+O(P_1(\Delta))$ at every order~\cite{bmP1}. The proof rests on
two-epoch bounds, which hold for every waiting-time law with bounded renewal
density:
\begin{align}
0\le A_\sigma-P_1(\Delta)&\le P_1(\ell_1)\big[\Psi(\ell_p)+\tau\|R\|_\infty P_1(\ell_p)\big],
\nonumber\\
|D_\sigma-P_1(\Delta)|&\le P_1(\ell_1)\big[\Psi(\ell_p)+\tau\|R\|_\infty P_1(\ell_p)\big]
+(2^{p-1}-1)P_1(\ell_*)^2 ,
\label{eq:two_epoch_bounds}
\end{align}
where $\ell_k$ is the span of the $k$-th block and $\ell_*=\min_k\ell_k$. The
crossover follows whenever the right-hand sides are negligible compared with
$P_1(\Delta)$.

The two structures correspond to two frozen-flow forms of the kernel. With
the frozen generator $\mathcal L_x:=\mathcal L_a+\epsilon x\mathcal L_I$,
\begin{equation}
\mathcal G(\Delta)\simeq\epsilon^2\,P_1(\Delta)\,
\mathcal L_I\Big[\int_{-\infty}^{\infty}\omega(x)\,e^{\mathcal L_x\Delta}\,\mathrm dx\Big]\mathcal L_I ,
\label{eq:kernel_w}
\end{equation}
with $\omega=\varrho$ when $c_n=b_n$ and $\omega(x)=x^2p(x)$ when $c_n=m_n$: the
moments of $\omega$ are $b_{n+2}$ and $m_{n+2}$, respectively. For Poissonian
renewal the Boolean form, with $P_1=e^{-\Delta/\tau}$, is exact at all
lags~\cite{bmCSF216}. For power-law tails the moment form holds at lags long
compared with the waiting-time scale~\cite{bmP1}: over a long memory interval
the noise has most likely held a single value $\xi$, the system has followed
the frozen flow at that value, and the factor $\xi^2$ comes from the two
couplings at the ends of the interval. The corresponding master equation,
\begin{equation}
\partial_tP(x\pv t)=\partial_x\big[C(x)P(x\pv t)\big]
+\epsilon^2\int_{t_0}^t\mathrm du\,P_1(t-u)\int_{-\infty}^{\infty}\mathrm d\xi\,\omega(\xi)\,
\partial_x\Big\{I(x)\,e^{\mathcal L_\xi(t-u)}\,\partial_x\big[I(x)P(x\pv u)\big]\Big\},
\label{eq:ME_w}
\end{equation}
contains all orders in $\epsilon$. Which weight is appropriate at long lags is
the question addressed in Sections~\ref{sec:fourth}--\ref{sec:exptails}, and
how much it matters for the reduced dynamics the question addressed in
Section~\ref{sec:dynamics}.

\subsection{The LIMI/CAM model}
The kernels are tested on the linear model with correlated additive and
multiplicative forcing
\begin{equation}
\dot x=-\gamma x+\epsilon\,\xi[t]\,(1+\beta x),
\label{eq:limi}
\end{equation}
widely used for skewed and heavy-tailed atmospheric and oceanic
statistics~\cite{ssJC22,psCHAOS22,sAR101,spCHAOS25} and for ENSO driven by
state-dependent forcing~\cite{bGRL43,bcmmCHAOS28,bmCHAOS31,ljJAS67,bmCHAOS34}.
Its frozen flows relax at the rates $\lambda(\xi)=\gamma-\epsilon\beta\xi$,
which we assume positive on the support of $p$ (stable regime). On the
first-moment sector every chain of the kernel~\eqref{eq:kernel_G} reduces to
the scalar factor $\beta^{n-1}e^{-\gamma\Delta}(1+\beta x)$, and the
stationary mean is~\cite{bmP1}
\begin{equation}
m_{\rm st}=\frac{\epsilon^2\beta\tilde K}{\gamma-\epsilon^2\beta^2\tilde K},
\qquad
\tilde K=\sum_{n\ge2}(\epsilon\beta)^{n-2}\int_0^\infty\mathrm d\Delta\,
e^{-\gamma\Delta}\,\frac{\Delta^{n-2}}{(n-2)!}\,\bar c_n(\Delta)\,P_1(\Delta),
\label{eq:limi_K}
\end{equation}
where $\bar c_n(\Delta)$ is the average of $c_n$ over the intermediate times,
uniformly distributed on the simplex $0<s_2<\dots<s_{n-1}<\Delta$. The
exact result, for any waiting-time law, follows from integrating
Eq.~\eqref{eq:limi} along a trajectory and decomposing at the first
renewal~\cite{bmP1}. Written in a form free of cancellations, it reads
\begin{equation}
m_{\rm st}=\epsilon\Big[\big\langle\xi\,\hat P_1(\lambda(\xi))\big\rangle_\xi
+\frac{\big\langle\hat f_e(\lambda(\xi))\big\rangle_\xi\,
\big\langle\xi\,\hat\Psi(\lambda(\xi))\big\rangle_\xi}
{\big\langle\lambda(\xi)\,\hat\Psi(\lambda(\xi))\big\rangle_\xi}\Big],
\label{eq:limi_exact}
\end{equation}
where hats denote Laplace transforms; it follows from
$m_{\rm st}=[\gamma\hat\Phi(\gamma)-1]/\beta$ of Paper~I, where
$\Phi(v):=\langle\exp[\epsilon\beta\int_0^v\xi(t)\,\mathrm dt]\rangle$, by
means of $z\hat P_1(z)=1-\hat f_e(z)$ and $1-\hat\psi(z)=z\hat\Psi(z)$. The three
closures compared in Paper~I replace $\tilde K$ by
\begin{equation}
\tilde K_2=b_2\hat P_1(\gamma),\qquad
\tilde K_{\rm Bool}=\int_{-\infty}^{\infty}\varrho(x)\,\hat P_1\big(\lambda(x)\big)\,\mathrm dx,
\qquad
\tilde K_{\rm mom}=\big\langle\xi^2\,\hat P_1\big(\lambda(\xi)\big)\big\rangle_\xi ,
\label{eq:limi_kernels}
\end{equation}
i.e.\ by the second-order truncation and by the kernel~\eqref{eq:kernel_w}
with $\omega=\varrho$ and $\omega=\xi^2p$. They correspond to $\bar c_n=0$ for $n>2$,
$\bar c_n=b_n$ and $\bar c_n=m_n$, respectively, and we denote by $m_2$,
$m_{\rm Bool}$ and $m_{\rm mom}$ the resulting stationary means. For the
symmetric Bernoulli law $m_{\rm Bool}=m_2$.

%% ---------------------------------------------------------------------
\section{The fourth-order index: two epochs tiling the span\label{sec:fourth}}
%% ---------------------------------------------------------------------

\begin{summary}
At fourth order the departure from the moment structure can be followed
exactly. An identity valid for every stationary renewal process expresses it
through histories in which two epochs tile the observation span, and makes
the criterion for the crossover explicit: tiling a long span with two epochs
must be much less likely than covering it with one. For waiting times with a
decreasing hazard rate the identity gives two-sided bounds, and for power-law
tails the exact rate and prefactor of the crossover.
\end{summary}

\paragraph{Two-epoch representation.} For any stationary renewal process with
$\tau<\infty$, the deficit $1-\rho_4$, i.e.\ the distance from the moment
value, obeys the exact identity
\begin{equation}
1-\rho_4=\frac{\mathcal T-\Xi}{P_1(\Delta)},
\label{eq:rho4_identity}
\end{equation}
where
\begin{align*}
\mathcal T&:=P_1(t_3-t_1)\,P_1(d_3)+\int_{t_2}^{t_3}\mathrm du\,f_e(u-t_1)\,P_1(t_4-u),\\
\Xi&:=\int_{t_2}^{t_3}\mathrm du\,f_e(u-t_1)\Big[\Psi(t_4-u)
+\int_u^{t_3}\mathrm du'\,\Big(R(u'-u)-\frac1\tau\Big)\Psi(t_4-u')\Big].
\end{align*}
Indeed, by Eq.~\eqref{eq:rho4},
$1-\rho_4=[P_1(\Delta)-A_{\{12\}\{34\}}+P_1(d_1)P_1(d_3)]/P_1(\Delta)$. In
Eq.~\eqref{eq:A1234} write $\tilde R=\delta+1/\tau+(R-1/\tau)$. Since
$P_1'=-f_e$, the constant part gives
$\int_u^{t_3}\tau^{-1}\Psi(t_4-u')\,\mathrm du'=P_1(d_3)-P_1(t_4-u)$, and
$\int_{t_2}^{t_3}f_e(u-t_1)\,\mathrm du=P_1(d_1)-P_1(t_3-t_1)$. Collecting
terms, $A_{\{12\}\{34\}}=P_1(\Delta)+P_1(d_1)P_1(d_3)-\mathcal T+\Xi$.

The probability $P_1(d_1)P_1(d_3)$ that the two outer pairs lie in
independent epochs has cancelled exactly: this is what the Boolean cumulant
removes. Since
$\mathcal T=\int_{t_2}^\infty\mathrm du\,f_e(u-t_1)\,P_1\big(t_4-\min(u,t_3)\big)$,
$\mathcal T$ is the probability that the epoch containing $t_1$ ends at some
$u>t_2$ and that an independent stationary copy of the process has no renewal
in $[\min(u,t_3),t_4]$: two epochs that together cover the whole span, the
first covering $t_1,t_2$ and the second covering $t_3,t_4$, with the junction
in the inner gap or beyond it. The term $\Xi$ corrects this for the renewal at
the junction (the $\delta$ in $\tilde R$) and for the deviation of the renewal
density from its mean. For Poissonian renewal $\mathcal T-\Xi=P_1(\Delta)$ and
$\rho_4\equiv0$. The crossover $\rho_4\to1$ occurs when $\mathcal T$ and $\Xi$
are negligible compared with $P_1(\Delta)$. For $\mathcal T$, this means that
covering a span with two epochs, whose lengths add up to $\Delta$, is much less
likely than covering it with one: $P_1(x)P_1(\Delta-x)\ll P_1(\Delta)$ for $x$
and $\Delta-x$ both large. For $\Xi$ it requires, in addition, that the
renewal density relaxes to its mean fast enough. The first condition is the
single-big-jump property of subexponential
distributions~\cite{foss2013,embrechts1997,vbbPRE100}, applied to the
single-epoch probability; it fails for exponential tails, for which
$P_1(x)P_1(\Delta-x)$ and $P_1(\Delta)$ are of the same order. The identity
also avoids the cancellation between $A_{\{12\}\{34\}}$ and
$P_1(d_1)P_1(d_3)$, and we use it for the numerical evaluation of $\rho_4$.

\paragraph{Decreasing hazard rate.} The heavy-tailed laws used in this work,
Eqs.~\eqref{eq:manneville} and~\eqref{eq:weibull}, have a non-increasing
hazard rate $\lambda_\psi=\psi/\Psi$ (decreasing failure rate, DFR): the longer an
epoch has lasted, the less likely it is to end. For these laws the renewal
density is non-increasing and controlled by $P_1$ (Lemma~\ref{lem:dfr} in
Appendix~\ref{app:dfr}): for every $t>0$,
\begin{equation}
0\le R(t)-\frac1\tau\le\frac{P_1(t)-\Psi(t)}{\tau\,[1-P_1(t)]},
\label{eq:dfr_bound}
\end{equation}
and $R(t)-1/\tau\sim P_1(t)/\tau$ for regularly varying tails. Both terms of
$\Xi$ are then non-negative, and $\Xi$ is at most the integral part of
$\mathcal T$.

\begin{corollary}[Two-sided fourth-order bounds for a decreasing hazard rate]
\label{cor:dfr}
Let $\psi$ have a non-increasing hazard rate, with $\psi(0)<\infty$ and
$\tau<\infty$. In the stationary regime, at all observation times,
\begin{equation}
\frac{\max\big\{P_1(t_3-t_1)\,P_1(d_3),\ P_1(t_4-t_2)\,P_1(d_1)\big\}}{P_1(\Delta)}
\le1-\rho_4\le\frac{\mathcal T}{P_1(\Delta)} ,
\label{eq:rho4_dfr_bounds}
\end{equation}
so that $\rho_4<1$: the moment value is approached from below. Moreover
$|R(t)-1/\tau|\le(C/\tau)\,P_1(t)$ for all $t\ge0$, with $C<\infty$.
\end{corollary}

\noindent The proof is given in Appendix~\ref{app:dfr}. The lower bound is the
probability of a tiling with the junction at an end of the inner gap,
relative to a single epoch; by time-reversal symmetry of stationary renewal
both ends count. The bound on $R$ is used repeatedly below.

\paragraph{Power-law tails.} For the Pareto/Manneville
density~\eqref{eq:manneville}, the leading correction to $\rho_4$ can be
obtained in closed form, in terms of the fractions $a_1$ and $a_3$ of the span
occupied by the outer gaps.

\begin{proposition}[Fourth-order deficit for Pareto/Manneville waiting times]
\label{prop:rho4_asympt}
In the stationary regime, for $\mu>2$ and fixed $a_1,a_3>0$,
\begin{equation}
1-\rho_4=\big[H_\mu(a_1)+H_\mu(a_3)\big]\Big(\frac{T}{\Delta}\Big)^{\mu-2}
\Big[1+O\Big(\big(T/\Delta\big)^{\min(\mu-2,1)}\Big)\Big],
\label{eq:g_closed}
\end{equation}
where
\[
H_\mu(a):=2^{2\mu-5}+(\mu-2)\int_a^{1/2}x^{1-\mu}(1-x)^{2-\mu}\,\mathrm dx ,
\]
and the correction carries an additional factor $\ln(\Delta/T)$ for $\mu=3$.
In particular $\rho_4\to1$ from below, at the rate $P_1(\Delta)$ of the
all-order crossover of Paper~I, which is therefore attained.
\end{proposition}

\noindent The proof, in Appendix~\ref{app:rho4}, evaluates $\mathcal T$
exactly in scaling form, with leading term
$[H_\mu(a_1)+H_\mu(a_3)](T/\Delta)^{2(\mu-2)}$, and bounds $\Xi$ with
Corollary~\ref{cor:dfr}: the renewal at the junction contributes a relative
correction $O(T/\Delta)$, the deviation of the renewal density from its mean a
relative correction $O((T/\Delta)^{\mu-2})$ for $\mu<3$ and $O(T/\Delta)$ for
$\mu>3$. For $\mu=5/2$, $H_{5/2}(a)=\sqrt{(1-a)/a}$.

The deficit thus decays at the same rate as $P_1(\Delta)$, with an explicit
prefactor that depends on the gap fractions only through the two outer gaps,
additively. The identity~\eqref{eq:rho4_identity} explains this structure:
$\mathcal T$ is a sum over the position of the junction between the two
epochs that cover the span. $H_\mu(a_1)$ collects the junctions in the first
half of the span and, after an integration by parts, $H_\mu(a_3)$ those in
the second half and beyond. For small outer fractions the junctions close to
the ends of the inner gap dominate, $H_\mu(a)\simeq a^{2-\mu}$, and
$1-\rho_4\simeq P_1(d_1)+P_1(d_3)$: one epoch covers an outer pair, the other
covers the rest of the span.

For a general regularly varying tail the same structure holds with $P_1$ in
place of the power law.

\begin{proposition}[Regularly varying tails at fourth order]
\label{prop:rho4_rv}
Let $\psi$ have a non-increasing hazard rate, with $\psi(0)<\infty$, and a
regularly varying tail $\Psi(\theta)=\theta^{-(\mu-1)}L(\theta)$, with
$\mu>2$, or $\mu=2$ and $\tau<\infty$. In the stationary regime, for fixed
$a_1,a_3>0$,
\begin{equation}
1-\rho_4=\big[H_\mu(a_1)+H_\mu(a_3)\big]\,P_1(\Delta)\,[1+o(1)] .
\label{eq:rho4_rv}
\end{equation}
\end{proposition}

\noindent For $\mu=2$, $H_2\equiv1/2$ and $1-\rho_4\simeq P_1(\Delta)$,
independently of the gap fractions. The proof is in Appendix~\ref{app:rho4}.
Neglecting in Eq.~\eqref{eq:rho4_identity} only the deviation of the renewal
density from its mean gives the more accurate approximation
\begin{equation}
1-\rho_4\simeq\frac{1}{P_1(\Delta)}\Big[\mathcal T
-\int_{t_2}^{t_3}\mathrm du\,f_e(u-t_1)\,\Psi(t_4-u)\Big],
\label{eq:rho4_P1form}
\end{equation}
which involves $P_1$ and its derivative alone, is exact for Poissonian
renewal, and becomes asymptotically exact under the hypotheses of
Proposition~\ref{prop:rho4_rv}. The slowly varying factors make the approach
to Eq.~\eqref{eq:rho4_rv} logarithmically slow, whereas
Eq.~\eqref{eq:rho4_P1form} is accurate already at moderate lags.

\begin{figure}[t]
\centering
\includegraphics[width=0.62\textwidth]{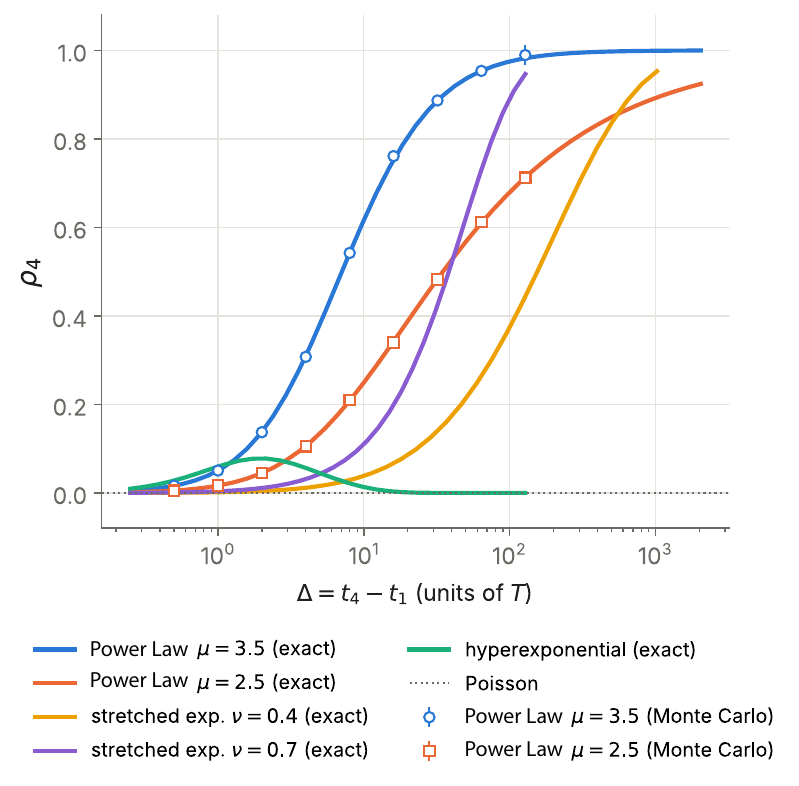}
\caption{The index $\rho_4$ of Eq.~\eqref{eq:rho4} in the stationary regime,
with $t_2=t_1+\Delta/4$ and $t_3=t_1+3\Delta/4$, for waiting times with a
decreasing hazard rate. Heavy tails: Pareto/Manneville,
Eq.~\eqref{eq:manneville}, with $\mu=3.5$ and $2.5$ (exact renewal
calculation, lines; Monte Carlo, symbols with statistical error bars), and
stretched exponential, Eq.~\eqref{eq:weibull}, with $\nu=0.4$ and $0.7$,
computed from Eq.~\eqref{eq:rho4_identity}; $T=1$. Exponential tail:
hyperexponential waiting times with $p=0.1$, $\Lambda_1=0.1$ and
$\Lambda_2=5$, lag in units of the mean waiting time. Dotted line: the
Poissonian value $\rho_4\equiv0$. Despite the decreasing hazard rate, $\rho_4$
returns to its Poissonian value for the exponential tail
(Proposition~\ref{prop:exp_all}), whereas it tends to one for the heavy tails
(Proposition~\ref{prop:rho4_asympt} and Theorem~\ref{thm:sexp}).}
\label{fig:rho4_decr}
\end{figure}

\begin{figure}[t]
\centering
\includegraphics[width=0.62\textwidth]{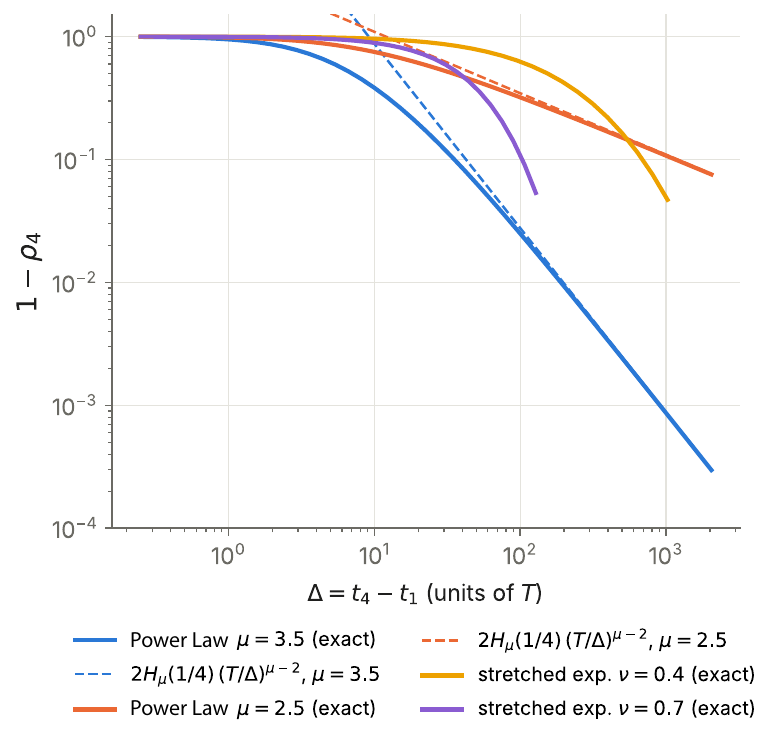}
\caption{The deficit $1-\rho_4$ for the heavy-tailed waiting times of
Fig.~\ref{fig:rho4_decr}, with the same observation times (exact renewal
calculation). Dashed lines: the asymptotic law~\eqref{eq:g_closed} for
Pareto/Manneville waiting times, which for the gap fractions
$(1/4,1/2,1/4)$ reads $2H_\mu(1/4)\,(T/\Delta)^{\mu-2}$. For stretched
exponentials the deficit decays faster than any power of $\Delta$, as
stated by Eq.~\eqref{eq:sexp}.}
\label{fig:rho4_deficit}
\end{figure}

\paragraph{Numerical checks.} Figure~\ref{fig:rho4_decr} shows $\rho_4$ for
Pareto/Manneville waiting times with $\mu=2.5$ and $3.5$, from the exact
renewal calculation and from a Monte Carlo simulation, and
Fig.~\ref{fig:rho4_deficit} compares the deficit $1-\rho_4$ with
Eq.~\eqref{eq:g_closed}. At $\Delta=2048\,T$ the ratio between the exact
$1-\rho_4$ and Eq.~\eqref{eq:g_closed} is $0.988$ ($\mu=2.5$) and $0.995$
($\mu=3.5$) for $(a_1,a_2,a_3)=(1/4,1/2,1/4)$, $0.991$ and $0.992$ for
$(0.1,0.3,0.6)$, and $0.989$ and $0.992$ for $(0.5,0.4,0.1)$. Between
$\Delta=1024\,T$ and $2048\,T$ the deviation from one decreases by a factor
between $1.49$ and $1.58$ for $\mu=2.5$, and by $1.98$--$1.99$ for
$\mu=3.5$, close to the factors $2^{\mu-2}\simeq1.41$ and $2$ predicted by the
correction term. For two survival functions with logarithmic corrections,
$\Psi(\theta)=(1+\theta)^{-3/2}/\ln(e+\theta)$ ($\mu=5/2$) and
$\Psi(\theta)=1/[(1+\theta)\ln^3(e+\theta)]$ ($\mu=2$, finite mean), with
$\theta$ in units of $T$, both with a decreasing hazard rate, the ratio between
the exact $1-\rho_4$ and Eq.~\eqref{eq:rho4_P1form} at $\Delta=2048\,T$ is
$0.996$ and $0.999$, respectively. The ratio to Eq.~\eqref{eq:rho4_rv} is
still $1.30$ and $2.10$, and decreases slowly with $\Delta$, as expected from
the slowly varying factors.

%% ---------------------------------------------------------------------
\section{All orders: residual times and stretched exponentials\label{sec:sexp}}
%% ---------------------------------------------------------------------

\begin{summary}
Stretched-exponential waiting times have finite moments and a finite
correlation time, yet covering a long span with one exceptional epoch remains
much more likely than covering it with two. Following the time to the next
renewal gives a representation of the renewal weights, valid for any
waiting-time law, in which the configurations with blocks in independent
epochs are removed exactly. For stretched exponentials it yields the
crossover at all orders, with a rate set by the cheapest tiling of the span by
two epochs. For the crossover, the relevant distinction is therefore heavy
versus exponential tails, not finite versus infinite correlation time.
\end{summary}

The two-epoch bounds~\eqref{eq:two_epoch_bounds} prove the crossover for
regularly varying tails, but they do not exploit the cancellation of the
configurations in which the blocks lie in independent epochs, which the
Boolean cumulant removes exactly. For stretched-exponential tails this
cancellation is essential: the probability $P_1(\ell_1)P_1(\ell_p)$ that two
independent epochs cover the outer blocks can exceed $P_1(\Delta)$ by orders
of magnitude, and the bounds are inconclusive. For sums of
stretched-exponential variables, likewise, the single-big-jump regime sets in
only beyond a scale that grows with the number of terms, after an
intermediate regime of moderate deviations~\cite{bhARXIV2026}. At fourth
order the identity~\eqref{eq:rho4_identity} removes the independent-epoch
configurations exactly. To do the same at every order we follow the residual
time $r(t)$, the time from $t$ to the next renewal. For a stationary renewal
process it is a Markov process with stationary density $f_e$: it decreases at
unit rate and, when it reaches zero, restarts at a value drawn from $\psi$. A
block of span $\ell$ contains no renewal if and only if the residual time at
its beginning exceeds $\ell$, and across a gap of length $g$ the residual time
is transported by the operator
\begin{equation}
(\mathcal U_g\varphi)(r)=\mathbf 1_{r>g}\,\varphi(r-g)
+\mathbf 1_{r\le g}\int_0^\infty K_{g-r}(r')\,\varphi(r')\,\mathrm dr',
\label{eq:Tg}
\end{equation}
where $K_t(r'):=\psi(t+r')+\int_0^tR(u)\,\psi(t-u+r')\,\mathrm du$ is the
density of the residual time a time $t$ after a renewal.
Let $(\mathcal M_\ell\varphi)(r):=\mathbf 1_{r>\ell}\,\varphi(r-\ell)$ and
$\langle f,\varphi\rangle:=\int_0^\infty f(r)\,\varphi(r)\,\mathrm dr$.

\begin{proposition}[Residual-time representation of the renewal weights]
\label{prop:residual}
For a stationary renewal process with $\tau<\infty$ and every
$\sigma=\{B_1,\dots,B_p\}\in\mathcal I(n)$, with blocks of spans $\ell_k$
separated by gaps $g_k:=t_{\min B_{k+1}}-t_{\max B_k}$,
\begin{equation}
D_\sigma=\big\langle f_e,\ \mathcal M_{\ell_1}\mathcal Q_{g_1}\mathcal M_{\ell_2}
\cdots\mathcal Q_{g_{p-1}}\mathcal M_{\ell_p}\mathbf 1\big\rangle,
\qquad
\mathcal Q_g\varphi:=\mathcal U_g\varphi-\langle f_e,\varphi\rangle\,\mathbf 1 .
\label{eq:Dsigma_res}
\end{equation}
Moreover $\mathcal Q_g=\mathcal S_g+\mathcal J_g$, where
$(\mathcal S_g\varphi)(r):=\mathbf 1_{r>g}\,\varphi(r-g)$ and, with $t:=g-r$,
\begin{equation}
(\mathcal J_g\varphi)(r)=-\mathbf 1_{r>g}\,\langle f_e,\varphi\rangle
+\mathbf 1_{r\le g}\int_0^\infty\Big[\psi(t+r')-\frac{\Psi(t+r')}{\tau}
+\int_0^t\Big(R(u)-\frac1\tau\Big)\psi(t-u+r')\,\mathrm du\Big]\varphi(r')\,\mathrm dr'.
\label{eq:Jg}
\end{equation}
The term with $\mathcal S_g$ at every gap equals $P_1(\Delta)$.
\end{proposition}

\begin{inwords}
The Boolean inversion acts only on the gaps. It replaces the transport across
each gap by its part $\mathcal Q_g$ that is not already factorized, so that
the configurations in which the blocks lie in independent epochs are removed
identically, at every order. The operator $\mathcal S_g$ describes an epoch
that crosses the gap. The four terms of $\mathcal J_g$ describe a junction in
the gap: an epoch that crosses the gap but is followed by an independent
stationary copy of the process, which is subtracted; a renewal in the gap
followed by a new epoch; the stationary part $\Psi/\tau$ of that new epoch,
which is also subtracted; and the deviation of the renewal density from its
mean. For $p=2$ they give the four terms of $\Xi-\mathcal T$ in
Eq.~\eqref{eq:rho4_identity}. The same construction with the age of the
current epoch in place of the residual time gives an equivalent
representation (Appendix~\ref{app:exp_all}), and for phase-type waiting times
the phase can replace both (Section~\ref{sec:exptails}).
\end{inwords}

\begin{theorem}[All-order crossover for stretched-exponential waiting times]
\label{thm:sexp}
Let $\psi$ be bounded and eventually non-increasing, with a
stretched-exponential tail,
\begin{equation}
\Psi(\theta)=\exp\big[-(\theta/T)^\nu+O(\ln\theta)\big],\qquad 0<\nu<1,
\label{eq:Psi_sexp}
\end{equation}
and let the renewal density satisfy $R(t)-1/\tau=O\big(t^{K}P_1(t)\big)$ for
some $K\ge0$. In the stationary regime, for every $\sigma\in\mathcal I(n)$
whose blocks all have size $\ge2$, there are constants $C_p$ and $N_p$, which
depend only on $\psi$ and on the number $p$ of blocks, such that for all
observation times
\begin{equation}
\Big|\frac{D_\sigma}{P_1(\Delta)}-1\Big|\le C_p\Big(1+\frac{\Delta}{T}\Big)^{N_p}
\exp\Big[-\Big(\frac{\Delta}{T}\Big)^{\nu}h_\sigma\Big],
\qquad
h_\sigma:=\min\Big\{h_\nu\Big(\frac{\ell_1}{\Delta}\Big),h_\nu\Big(\frac{\ell_p}{\Delta}\Big)\Big\},
\label{eq:thm_sexp}
\end{equation}
where $h_\nu(a):=a^\nu+(1-a)^\nu-1>0$ for $0<a<1$. Consequently, with fixed
gap fractions, $D_\sigma=P_1(\Delta)\big[1+O\big(e^{-c(\Delta/T)^\nu}\big)\big]$
for every $c<h_\sigma$, and, for every
$c<\min_\sigma h_\sigma=\min\{h_\nu(a_1),h_\nu(a_{n-1})\}$,
$c_n=m_n+O\big(e^{-c(\Delta/T)^\nu}\big)$ and
$\doubleangle{\xi(t_1)\cdots\xi(t_n)}^{(G)}
=m_n\,P_1(\Delta)+O\big(P_1(\Delta)\,e^{-c(\Delta/T)^\nu}\big)$.
\end{theorem}

\begin{corollary}[Decreasing hazard rate]
\label{cor:sexp_dfr}
If $\psi$ has a non-increasing hazard rate, with $\psi(0)<\infty$, and the
tail~\eqref{eq:Psi_sexp}, the hypotheses of Theorem~\ref{thm:sexp} hold, with
$K=0$. In particular the theorem holds for the stretched-exponential
density~\eqref{eq:weibull}.
\end{corollary}

\noindent Indeed, $\psi=\lambda_\psi\Psi$ is then non-increasing and bounded by
$\psi(0)$, and Corollary~\ref{cor:dfr} gives
$|R-1/\tau|\le(C/\tau)P_1$.

\begin{inwords}
For stretched exponentials a long span is still much more likely to be
covered by one epoch than by two epochs whose lengths add up to the span:
since $x^\nu$ is strictly subadditive, a junction at a fraction $a$ of the
span costs, up to powers of $\Delta$, the additional factor
$\exp[-(\Delta/T)^\nu h_\nu(a)]$, which beats any power of $\Delta$. After the
Boolean inversion only such tilings of the span survive, because the
configurations with blocks in independent epochs, which may dominate the
correlation functions, are removed identically by
Eq.~\eqref{eq:Dsigma_res}. The cheapest tiling has two epochs, one of which
covers exactly the first or the last block, and its cost sets the rate. All
the weights $D_\sigma$ of interval partitions without singleton blocks then
approach $P_1(\Delta)$, and the sum over $\sigma$ rebuilds the moments. The
$G$-cumulants therefore take the single-epoch form $m_nP_1(\Delta)$ at all
orders, the contribution of the histories in which the noise stays frozen
over the whole span at a value drawn from $p(\xi)$, even when the correlation
functions do not.
\end{inwords}

\noindent\emph{Proof outline.} Insert $\mathcal Q_g=\mathcal S_g+\mathcal J_g$
and the four terms of Eq.~\eqref{eq:Jg} in Eq.~\eqref{eq:Dsigma_res}. Every
term other than $P_1(\Delta)$ is an integral, over at most $2(p-1)$ junction
points lying in the gaps, of a product of factors $f_e$, $\psi$, $\Psi$, $P_1$
or $R-1/\tau$, one for each of the pieces into which the junctions divide
$[t_1,t_n]$. The first piece contains the first block, and the last piece
the last block. Under the hypotheses each factor is bounded by a power of the
length of its piece times $\exp[-(\text{length}/T)^\nu]$, and the
subadditivity and concavity of $x^\nu$ give Eq.~\eqref{eq:thm_sexp}. The
complete proof is given in Appendix~\ref{app:thm_sexp}.

\medskip
The proof uses the stretched-exponential form only through two properties of
$P_1$: a product of single-epoch probabilities is bounded, up to a power of the
total length, by the single-epoch probability of that length, and a tiling of
a span by two epochs, each covering a fixed fraction of it, is suppressed by
more than any power of $\Delta$. Any waiting-time law with these two
properties, and with $\psi$, $\Psi$ and $R-1/\tau$ bounded by powers times
$P_1$, has the same all-order crossover. Power laws have the first property
but not the second: the suppression is then only by a factor of order
$P_1(\Delta)$, which the powers of $\Delta$ produced by the integration over
the junctions would absorb, and the proof of Paper~I relies instead on the
sharper bounds~\eqref{eq:two_epoch_bounds}.

At fourth order the exponent in Eq.~\eqref{eq:thm_sexp} is attained.

\begin{proposition}[Fourth-order rate for stretched exponentials]
\label{prop:sexp}
Let $\psi$ have a non-increasing hazard rate, with $\psi(0)<\infty$, and the
tail~\eqref{eq:Psi_sexp}. In the stationary regime, with fixed gap fractions
$a_i=d_i/\Delta$,
\begin{equation}
\ln\big(1-\rho_4\big)=-\Big(\frac{\Delta}{T}\Big)^{\nu}\,
\min\big\{h_\nu(a_1),h_\nu(a_3)\big\}+O(\ln\Delta).
\label{eq:sexp}
\end{equation}
\end{proposition}

\begin{proof}
Since $\Psi=\exp[-(\theta/T)^\nu+O(\ln\theta)]$, also
$P_1(x)=\exp[-(x/T)^\nu+O(\ln x)]$. The lower bound in
Eq.~\eqref{eq:rho4_dfr_bounds} gives
$\ln(1-\rho_4)\ge-(\Delta/T)^\nu\min\{h_\nu(a_1),h_\nu(a_3)\}-O(\ln\Delta)$.
By Corollary~\ref{cor:sexp_dfr}, Theorem~\ref{thm:sexp} applies to
$\sigma=\{12\}\{34\}$, for which $D_\sigma/P_1(\Delta)=\rho_4$, $\ell_1=d_1$
and $\ell_2=d_3$, and gives the opposite inequality.
\end{proof}

Stretched-exponential waiting times have finite moments of all orders and a
finite correlation time, yet their $G$-cumulants reach the moment structure
too. The approach is faster than for power laws, as a stretched exponential
of $\Delta$. Its rate is set by the cheaper of the two tilings of the span by
two epochs with the junction at an end of the inner gap, and therefore
depends on the arrangement of the observation times; for power laws only the
prefactor does. Figures~\ref{fig:rho4_decr} and~\ref{fig:rho4_deficit} show
$\rho_4$ and $1-\rho_4$ for Eq.~\eqref{eq:weibull} with $\nu=0.4$ and $0.7$,
computed from Eq.~\eqref{eq:rho4_identity} with the exact renewal density. For
$\nu=0.7$ and gap fractions $(1/4,1/2,1/4)$ the probability
$P_1(d_1)P_1(d_3)$ of two independent epochs exceeds $P_1(\Delta)$ by a
factor of about $4\times10^3$ at $\Delta=128\,T$: the correlation function
$C_4$ is then dominated by $C_2(t_1,t_2)\,C_2(t_3,t_4)$, and the
bounds~\eqref{eq:two_epoch_bounds} are inconclusive. Nevertheless
$1-\rho_4=0.054$ there, and it keeps decreasing. The local decay rate
$-\mathrm d\ln(1-\rho_4)/\mathrm d(\Delta/T)^\nu$ grows towards
$h_\nu(1/4)$: for $\nu=0.4$ [$h_{0.4}(1/4)=0.466$] it is $0.27$ on
$[256,512]\,T$ and $0.31$ on $[512,1024]\,T$; for $\nu=0.7$
[$h_{0.7}(1/4)=0.197$] it is $0.13$ on $[64,96]\,T$ and $0.15$ on
$[96,128]\,T$. The difference is due to the logarithmic term in
Eq.~\eqref{eq:sexp}. In both cases $\rho_4=1/2$ at a lag of about twenty mean
waiting times.

\paragraph{Sixth order.} Paper~I reported the sixth-order weights for
power-law waiting times, the two-block ones from Eq.~\eqref{eq:A1234} and
the three-block one from a direct renewal calculation~\cite{bmP1}. The
residual-time representation gives them all in the same way, for any
waiting-time law, and explains the value of the three-block weight. At $n=6$, with equal gaps $d_i=\Delta/5$, four interval
partitions without singleton blocks other than $1_6$ contribute:
$\{12\}\{3456\}$, $\{1234\}\{56\}$, $\{123\}\{456\}$ and
$\{12\}\{34\}\{56\}$. We computed all their weights from the residual-time
representation~\eqref{eq:Dsigma_res} (Appendix~\ref{app:numerics}); for
power-law waiting times they coincide with those of Paper~I. A
two-block weight depends only on the end points of its blocks, and is
therefore the fourth-order quantity~\eqref{eq:rho4} evaluated at the four
times $t_{\min B_1}$, $t_{\max B_1}$, $t_{\min B_2}$ and $t_{\max B_2}$.
Proposition~\ref{prop:rho4_asympt} then predicts
$1-r_\sigma\simeq[H_\mu(a_1)+H_\mu(a_3)](T/\Delta)^{\mu-2}$ for power laws,
with outer fractions $(a_1,a_3)=(1/5,3/5)$ for $\{12\}\{3456\}$ and
$\{1234\}\{56\}$, and $(2/5,2/5)$ for $\{123\}\{456\}$. At $\Delta=2000\,T$
the ratio between the exact deficit and this prediction is $0.996$ for both
partitions when $\mu=2.5$, and $0.995$ and $0.996$ when $\mu=3.5$. For the
three-block partition, Eq.~\eqref{eq:Dsigma_res} gives exactly
\[
D_{\{12\}\{34\}\{56\}}-P_1(\Delta)=\big[D_{\{12\}\{3456\}}-P_1(\Delta)\big]
+\big[D_{\{1234\}\{56\}}-P_1(\Delta)\big]+\mathcal D_2,
\]
where $\mathcal D_2$ collects the terms with a junction in both gaps between
the blocks. Since these are of higher order, the three-block deficit tends to
the sum of the two two-block deficits, $(1-r_\sigma)/P_1(\Delta)\to2\times2.816=5.632$
for $\mu=2.5$. Table~\ref{tab:n6} collects the results for $\mu=2.5$. All the
normalized weights tend to one, with deficits proportional to $P_1(\Delta)$,
and the three-block deficit approaches $5.632$, with a difference that
decreases approximately as $\Delta^{-1/2}$, the order of the corrections in
Eq.~\eqref{eq:g_closed}. A Monte Carlo estimate of the three-block weight,
with $2\times10^6$ stationary trajectories per lag and the Boolean joint
cumulant of the three indicators computed on the same sample, agrees with
these values; the largest difference, at $\Delta=300\,T$, is $2.1$ standard
errors. For $\mu=3.5$ the deficits are much smaller:
$r_{\{12\}\{34\}\{56\}}=0.828$ at $\Delta=30\,T$ and $0.964$ at $100\,T$, and
$(1-r_\sigma)/P_1(\Delta)=40.4$ at $3000\,T$, twice the two-block value at
the same lag, $20.2$ (asymptotically $20.3$).

Table~\ref{tab:n6w} gives the deficits of the same weights for the
stretched-exponential law~\eqref{eq:weibull}, with $\nu=0.4$ and $0.7$. By
Eq.~\eqref{eq:thm_sexp} they vanish as $\exp[-h_\sigma(\Delta/T)^\nu]$, up to
powers of $\Delta$, with $h_\sigma=h_\nu(1/5)$ for $\{12\}\{3456\}$ and
$\{12\}\{34\}\{56\}$, whose first block spans $\Delta/5$, and
$h_\sigma=h_\nu(2/5)$ for $\{123\}\{456\}$. All the deficits vanish, although
the two-epoch term $P_1(\Delta/5)^2$ that enters the
bounds~\eqref{eq:two_epoch_bounds} exceeds $P_1(\Delta)$ by up to fourteen
orders of magnitude for $\nu=0.7$. The secant slope $\hat h$ of
$-\ln(1-r_\sigma)$ against $(\Delta/T)^\nu$ grows towards $h_\sigma$, slowly
because of the power-law prefactors, as at fourth order: for
$\{12\}\{34\}\{56\}$ it reaches $0.318$ at $\Delta=1280\,T$ for $\nu=0.4$,
against $h_{0.4}(1/5)=0.440$, and $0.171$ at $\Delta=640\,T$ for $\nu=0.7$,
against $h_{0.7}(1/5)=0.180$; for $\{123\}\{456\}$ it reaches $0.371$ and
$0.207$, against $h_{0.4}(2/5)=0.508$ and $h_{0.7}(2/5)=0.226$. As for power
laws, the three-block deficit tends to the sum of the two-block deficits of
$\{12\}\{3456\}$ and $\{1234\}\{56\}$: for $\nu=0.7$ and $\Delta\ge320\,T$
they agree to better than $0.1\%$. A Monte Carlo estimate for $\nu=0.7$, with
$5\times10^7$ and $6\times10^8$ stationary trajectories, gives
$r_{\{12\}\{34\}\{56\}}=0.0727(12)$ at $\Delta=10\,T$ and $0.1936(20)$ at
$20\,T$, against the exact values $0.0729$ and $0.1923$.

\begin{table}[t]
\centering
\caption{Normalized weights $r_\sigma=D_\sigma/P_1(\Delta)$ of the interval
partitions without singleton blocks at sixth order, for stationary
Pareto/Manneville waiting times with $\mu=2.5$ and equal gaps $d_i=\Delta/5$,
from the residual-time representation~\eqref{eq:Dsigma_res}. By symmetry,
$r_{\{1234\}\{56\}}=r_{\{12\}\{3456\}}$. The same values were obtained in
Paper~I from Eq.~\eqref{eq:A1234} and from a direct renewal calculation. Last
row:
asymptotic values from
Proposition~\ref{prop:rho4_asympt}; for the three-block partition, twice the
two-block value.}
\label{tab:n6}
\smallskip
\begin{tabular}{rcccccc}
\hline
$\Delta/T$ & $P_1(\Delta)$ & $r_{\{12\}\{3456\}}$ & $r_{\{123\}\{456\}}$ &
$r_{\{12\}\{34\}\{56\}}$ & $\dfrac{1-r_{\{12\}\{3456\}}}{P_1(\Delta)}$ &
$\dfrac{1-r_{\{12\}\{34\}\{56\}}}{P_1(\Delta)}$\\[1ex]
\hline
$30$   & $0.180$  & $0.541$ & $0.590$ & $0.326$ & $2.56$ & $3.75$\\
$100$  & $0.0995$ & $0.730$ & $0.763$ & $0.548$ & $2.71$ & $4.54$\\
$300$  & $0.0576$ & $0.840$ & $0.860$ & $0.712$ & $2.77$ & $5.00$\\
$1000$ & $0.0316$ & $0.912$ & $0.923$ & $0.833$ & $2.80$ & $5.29$\\
$3000$ & $0.0183$ & $0.949$ & $0.955$ & $0.901$ & $2.81$ & $5.44$\\
\hline
asymptotic & & & & & $2.816$ & $5.632$\\
\hline
\end{tabular}
\end{table}

\begin{table}[t]
\centering
\caption{Deficits $1-r_\sigma$ of the sixth-order weights for the
stretched-exponential law~\eqref{eq:weibull}, with equal gaps
$d_i=\Delta/5$, from the residual-time representation~\eqref{eq:Dsigma_res}.
$\hat h$: secant slope of $-\ln(1-r_{\{12\}\{34\}\{56\}})$ against
$(\Delta/T)^\nu$ between $\Delta/2$ and $\Delta$, to be compared with
$h_\nu(1/5)$, which is $0.440$ for $\nu=0.4$ and $0.180$ for $\nu=0.7$. Last
column: the two-epoch probability that enters the
bounds~\eqref{eq:two_epoch_bounds}, relative to $P_1(\Delta)$. Halving the
grid step changes the deficits by less than $10^{-5}$ (relative).}
\label{tab:n6w}
\smallskip
\small
\setlength{\tabcolsep}{4pt}
\begin{tabular}{cccccccc}
\hline
$\nu$ & $\Delta/T$ & $P_1(\Delta)$ & $1-r_{\{12\}\{3456\}}$ & $1-r_{\{123\}\{456\}}$ &
$1-r_{\{12\}\{34\}\{56\}}$ & $\hat h$ & $\dfrac{P_1(\Delta/5)^2}{P_1(\Delta)}$\\[1ex]
\hline
$0.4$ & $40$ & $0.136$ & $0.742$ & $0.691$ & $0.889$ & $0.062$ & $1.96$\\
 & $80$ & $0.0479$ & $0.577$ & $0.512$ & $0.773$ & $0.100$ & $2.37$\\
 & $160$ & $0.0109$ & $0.384$ & $0.318$ & $0.584$ & $0.152$ & $2.89$\\
 & $320$ & $1.40\times10^{-3}$ & $0.204$ & $0.153$ & $0.349$ & $0.211$ & $3.50$\\
 & $640$ & $8.28\times10^{-5}$ & $0.0786$ & $0.0519$ & $0.147$ & $0.269$ & $4.17$\\
 & $1280$ & $1.77\times10^{-6}$ & $0.0195$ & $0.0108$ & $0.0382$ & $0.318$ & $4.80$\\
\hline
$0.7$ & $20$ & $1.19\times10^{-3}$ & $0.625$ & $0.549$ & $0.808$ & $0.044$ & $24.9$\\
 & $40$ & $9.30\times10^{-6}$ & $0.364$ & $0.282$ & $0.558$ & $0.073$ & $183$\\
 & $80$ & $3.05\times10^{-9}$ & $0.127$ & $0.0786$ & $0.228$ & $0.108$ & $4.18\times10^{3}$\\
 & $160$ & $5.73\times10^{-15}$ & $0.0176$ & $7.37\times10^{-3}$ & $0.0345$ & $0.141$ & $5.95\times10^{5}$\\
 & $320$ & $2.46\times10^{-24}$ & $5.10\times10^{-4}$ & $1.06\times10^{-4}$ & $1.02\times10^{-3}$ & $0.162$ & $1.62\times10^{9}$\\
 & $640$ & $1.29\times10^{-39}$ & $1.18\times10^{-6}$ & $6.87\times10^{-8}$ & $2.36\times10^{-6}$ & $0.171$ & $5.29\times10^{14}$\\
\hline
\end{tabular}
\end{table}

%% ---------------------------------------------------------------------
\section{Exponential tails: conditional return to the Boolean
structure\label{sec:exptails}}
%% ---------------------------------------------------------------------

\begin{summary}
Waiting-time laws with exponential tails form a different long-time regime.
A long epoch is no longer exceptional: coverings of a long span by several
epochs remain competitive with a single long epoch, and there is no
crossover to the moments. An exponential tail does not, however, restore the
Poissonian structure by itself. The contributions in which an epoch crosses a
gap cancel against those of the renewals that end it, and the coefficients
return to their Boolean values, at all orders, when the renewal process
forgets a long epoch faster than such an epoch ends. Otherwise, as for very
regular waiting times such as Gamma laws of integer shape $k\ge4$, the
fourth-order coefficient has no limit. When the coefficients return to their
Boolean values, the long-lag memory kernel keeps the Poissonian form, weighted
by the Boolean L\'evy measure.
\end{summary}

For heavy tails, $P_1(x)P_1(\Delta-x)\ll P_1(\Delta)$ when $x$ and $\Delta-x$
are both large: tiling a span with two epochs is much less likely than
covering it with one. For power laws the second epoch costs an additional
factor of order $(T/\Delta)^{\mu-2}$, for stretched exponentials a factor
$\exp[-c\,(\Delta/T)^\nu]$. For an exponential tail,
$\Psi(\theta)\simeq K\,e^{-\gamma_\psi\theta}$, one has instead
$P_1(x)P_1(\Delta-x)\simeq\kappa\,P_1(\Delta)$, with
$\kappa:=K/(\gamma_\psi\tau)$ independent of $x$, and multi-epoch
configurations are not suppressed. An exponential tail therefore rules out
the crossover to moments. For a decreasing hazard rate this follows at once
from Corollary~\ref{cor:dfr}: its lower bound tends to $\kappa$, so that
$\rho_4\le1-\kappa+o(1)$. By itself, however, an exponential tail does not
imply the return to the Boolean structure. In the identity~\eqref{eq:rho4_identity}, written as
$\rho_4=[P_1(\Delta)-\mathcal T+\Xi]/P_1(\Delta)$, all the terms are then
proportional to $P_1(\Delta)$, with coefficients at most linear in $d_2$, and
$\rho_4\to0$ requires an exact cancellation of their leading parts. Only in
the Poissonian case does this cancellation hold identically, at every lag, so
that $\rho_4\equiv0$. For any other exponential tail it can hold only
asymptotically, and it does when the renewal process forgets the long epoch
faster than such an epoch ends: after a long epoch the process is not in its
stationary state, and this memory must be erased across the gap between the
blocks faster than the probability that a single epoch covers the gap decays.
The rate at which this memory is erased is
\begin{equation}
\delta:=\min\big\{-\operatorname{Re}s:\ \hat\psi(s)=1,\ s\ne0\big\},
\label{eq:delta_def}
\end{equation}
the distance from the imaginary axis of the nonzero poles of
$\hat R=\hat\psi/(1-\hat\psi)$. When $\hat\psi$ is meromorphic beyond
$\operatorname{Re}s=-\delta$, it is in general the rate at which the renewal
density relaxes to its mean; for phase-type laws this holds exactly
(Proposition~\ref{prop:phasetype}). The pole of $\hat\psi$ at $s=-\gamma_\psi$ is not a pole
of $\hat R$, since $\hat R\to-1$ there.

\begin{proposition}[All-order return to the Boolean class for exponential tails]
\label{prop:exp_all}
Assume that, for some $K,\gamma_\psi,\eta>0$,
\begin{equation}
\Psi(\theta)=K e^{-\gamma_\psi\theta}\big[1+O(e^{-\eta\theta})\big],\qquad
\psi(\theta)=\gamma_\psi K e^{-\gamma_\psi\theta}\big[1+O(e^{-\eta\theta})\big],
\label{eq:exp_tail_hyp}
\end{equation}
and that $R(t)-1/\tau=O(e^{-\delta' t})$ for some $\delta'>\gamma_\psi$. Let
$\delta_*:=\min\{\delta',\gamma_\psi+\eta\}$. In the stationary regime, for
every $\sigma\in\mathcal I(n)$ with $p\ge2$ blocks there is $C_p$, which
depends only on $\psi$ and $p$, such that
\begin{equation}
\frac{|D_\sigma|}{P_1(\Delta)}\le C_p\,(1+\Delta)^{2p}\,
e^{-(\delta_*-\gamma_\psi)\sum_kg_k} .
\label{eq:exp_all_bound}
\end{equation}
Consequently, with fixed gap fractions, $D_\sigma/P_1(\Delta)\to0$ for every
$\sigma\ne1_n$, and at every order
$\doubleangle{\xi(t_1)\cdots\xi(t_n)}^{(G)}=b_n\,P_1(\Delta)+o\big(P_1(\Delta)\big)$.
\end{proposition}

\begin{inwords}
An exponential tail makes a long epoch memoryless: once its age is large, the
hazard rate is constant. Across a gap the process forgets its initial state in
two steps: the current epoch must end, which takes a time of order
$1/\gamma_\psi$, and the renewal process started there must relax, at the
rate $\delta'$. The first step costs nothing. The contributions of order
$e^{-\gamma_\psi g}$, in which the initial epoch crosses the whole gap, cancel
exactly against those of the renewals that end that epoch, because the
renewal density, continued to the decay rate of the tail, vanishes there. The
coupling across the gap then decays at the rate $\delta_*$, faster than the
single-epoch probability, and only the single-epoch term $b_nP_1(\Delta)$
survives.
\end{inwords}

\noindent The proof, in Appendix~\ref{app:exp_all}, uses the age of the
current epoch as the Markovian state. For $p=2$ it gives
$|\rho_4|\le C(1+\Delta)^4e^{-(\delta_*-\gamma_\psi)d_2}$. For Poissonian
renewal, $K=1$, $\gamma_\psi=1/\tau$, $\kappa=1$ and $R\equiv1/\tau$, and the
bound is replaced by the identity $D_\sigma\equiv0$. The physical reason for
the return is that an exponential tail is memoryless: an epoch that has
already lasted long ends at the constant rate $\gamma_\psi$, independently of
its age. A long epoch is then no longer exceptional: tilings of the span by
several epochs have the same order of magnitude as a single epoch, and, since
the hazard rate is asymptotically constant, they combine as in the Poissonian
case. If, moreover, the renewal process forgets a long epoch faster than such
an epoch ends, the long-lag sector of the process is effectively Poissonian,
and the exact results of Ref.~\cite{bmCSF216}, among them the Boolean
resummation of the memory kernel, extend to the long-lag behaviour of these
processes, with $P_1$ in place of the Poissonian exponential.

Conversely, if $\delta<\gamma_\psi$ the renewal density keeps the memory of
the long epoch for longer than a single epoch survives. The roots of
$\hat\psi(s)=1$ with $-\gamma_\psi<\operatorname{Re}s<0$ cannot be real,
since $\hat\psi(s)>1$ for real $s<0$ in that strip, so the slowest part of
$R-1/\tau$ oscillates and decays more slowly than $P_1$. In $\Xi$ it is
multiplied by single-epoch factors whose arguments, together with its own,
add up to the span, and its contribution to $\Xi/P_1(\Delta)$ grows as
$e^{(\gamma_\psi-\delta)d_2}$, with an oscillating phase. The index $\rho_4$
then has no limit.

\paragraph{Numerical checks.} We computed $\rho_4$ from the exact
identity~\eqref{eq:rho4_identity}, for gap fractions $(1/4,1/2,1/4)$
(Figs.~\ref{fig:rho4_decr} and~\ref{fig:rho4_incr}; the numerical values are
listed in Appendix~\ref{app:numerics}). Both a decreasing hazard rate
(hyperexponential waiting times, with $\gamma_\psi=0.1$ and $\delta=0.59$) and
an increasing one (hypoexponential waiting times, with $\gamma_\psi=1$ and
$\delta=3$) return to $\rho_4=0$, at the rate $(\delta-\gamma_\psi)a_2$. These
laws are of phase type. As a law that is not, with a Laplace transform that
is not rational, we took $\Psi(\theta)=e^{-\theta}\big(1+e^{-\theta^2}\big)/2$,
for which Eq.~\eqref{eq:exp_tail_hyp} holds with $\gamma_\psi=1$ and any
$\eta$. The nonzero root of $\hat\psi(s)=1$ closest to the imaginary axis is
$s=-1.71567$, so that $\delta=1.71567>\gamma_\psi$, and the renewal density
relaxes at this rate. Then $\rho_4=1.08\times10^{-2}$, $5.26\times10^{-3}$,
$2.57\times10^{-3}$ and $1.26\times10^{-3}$ at $\Delta=10$, $12$, $14$ and
$16$, with a local decay rate $0.3578$, equal to
$(\delta-\gamma_\psi)a_2=0.35784$.

Gamma waiting times of shape $k$ and unit mean, $\hat\psi(s)=[k/(k+s)]^k$,
show what happens when the condition fails. Their pole at $s=-k$ has order
$k$, outside the hypotheses~\eqref{eq:exp_tail_hyp}, and
$\delta=k[1-\cos(2\pi/k)]$ exceeds $\gamma_\psi=k$ only for $k<4$. For $k=2$
and $3$, $\rho_4$ still tends to zero, as predicted by
Proposition~\ref{prop:phasetype} below, which holds for poles of any order.
For $k=4$, $\delta=\gamma_\psi$ and $\rho_4$ oscillates with an amplitude
that grows as $\Delta^3$, without a limit; for $k>4$ the oscillations grow exponentially,
because the quasi-periodic part of the renewal density decays more slowly than
the probability of a single epoch. The effective coefficient $c_4$ is then not
even confined between $b_4$ and $m_4$.

\begin{figure}[t]
\centering
\includegraphics[width=0.62\textwidth]{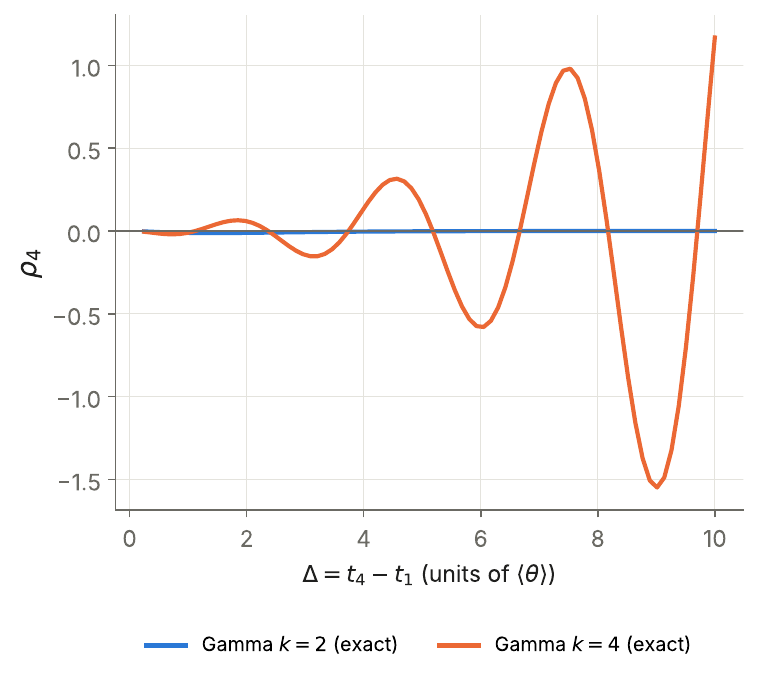}
\caption{The index $\rho_4$ in the stationary regime, with the observation
times of Fig.~\ref{fig:rho4_decr}, for waiting times with an increasing hazard
rate: Gamma laws of shape $k=2$ and $4$ and unit mean,
$\hat\psi(s)=[k/(k+s)]^k$ (exact renewal calculation; lag in units of the
mean waiting time $\tau$). For $k=2$, $\delta>\gamma_\psi$ and
$\rho_4$ tends to zero. For $k=4$, $\delta=\gamma_\psi$ and $\rho_4$
oscillates with growing amplitude, without a limit.}
\label{fig:rho4_incr}
\end{figure}

\paragraph{Phase-type waiting times.} The exponential-tailed laws used above,
hyperexponential, hypoexponential and Gamma of integer shape, belong to a
broad class with a direct physical interpretation: waiting times that end only
after the system has gone through a sequence of hidden internal states. A
switching event often requires several elementary Markovian steps that are not
observed individually. The dwell-time densities of a single ion channel, whose
observed open and closed states are aggregates of several kinetic states, are
sums of exponentials~\cite{chPRSB211}, and so are those of the waiting times
between the turnovers of a single enzyme, which proceed through intermediate
states~\cite{kcmexJPCB109}. Steps in series make the waiting time more regular
than an exponential one, with an increasing hazard rate, as for the
hypoexponential and Erlang laws; alternative channels in parallel, or a
heterogeneous population of epochs, make it more irregular, with a decreasing
hazard rate, as for the hyperexponential law. These laws are also the standard
Markovian approximation of an arbitrary waiting-time law, since they are dense
among the distributions on $(0,\infty)$~\cite{asmussen2003}: with a finite
number of hidden states they turn a non-Markovian renewal process into a
finite Markov chain. They thus describe non-Poissonian renewal with a short
memory, as opposed to heavy-tailed waiting times, whose tails no finite number
of hidden states can reproduce.

A waiting time is of phase type~\cite{neuts1981,asmussen2003} when it is the
absorption time of an auxiliary Markov chain with $m$ states, the phases: each
epoch starts in phase $i$ with probability $\alpha_i$, the phase jumps from
$i$ to $j\ne i$ at the rate $S_{ij}\ge0$, and the epoch ends, i.e.\ a renewal
occurs, from phase $i$ at the rate $-(S\mathbf 1)_i\ge0$. With $\alpha$ the
row vector of initial probabilities and $\mathbf 1$ the column vector of ones,
$\Psi(\theta)=\alpha\,e^{S\theta}\mathbf 1$ and
$\hat\psi(s)=\alpha(s-S)^{-1}(-S\mathbf 1)$ is rational. The exponential law
is the case $m=1$; the hyperexponential law has two phases in parallel,
$\alpha=(p,1-p)$ and $S=\operatorname{diag}(-\Lambda_1,-\Lambda_2)$; the
hypoexponential and Erlang laws have phases in series, e.g.\ $\alpha=(1,0)$
and $S=\big(\begin{smallmatrix}-1&1\\0&-2\end{smallmatrix}\big)$ for the sum
of two exponential times with rates $1$ and $2$. The renewal process becomes
Markovian once the current phase $J(t)$ is added to it: $J$ is a finite Markov
chain with generator $\mathbb G=S-S\mathbf 1\alpha$, in which a renewal
restarts the phase from $\alpha$, whereas $e^{S\theta}$ is its evolution
killed at the first renewal. In the stationary regime the phase is distributed
according to the stationary vector $\pi$ of $\mathbb G$, and
$P_1(\Delta)=\pi\,e^{S\Delta}\mathbf 1$.

\begin{proposition}[Phase-type waiting times: exact weights]
\label{prop:phasetype}
Let $\psi$ be phase-type, $\Psi(\theta)=\alpha\,e^{S\theta}\mathbf 1$, with
every phase reachable from the initial vector $\alpha$, so that the phase
generator $\mathbb G:=S-S\mathbf 1\alpha$ is irreducible, with stationary
vector $\pi>0$. Let $\gamma_S:=-\max\operatorname{Re}\operatorname{spec}(S)$
and $\delta_{\mathbb G}:=-\max\{\operatorname{Re}\lambda:\lambda\in
\operatorname{spec}(\mathbb G),\lambda\ne0\}$. In the stationary regime, for
every $\sigma=\{B_1,\dots,B_p\}\in\mathcal I(n)$ with $p\ge2$ blocks, of spans
$\ell_k$, separated by gaps $g_k$,
\begin{equation}
D_\sigma=\pi\,e^{S\ell_1}\,Q(g_1)\,e^{S\ell_2}\,Q(g_2)\cdots Q(g_{p-1})\,
e^{S\ell_p}\,\mathbf 1,\qquad Q(g):=e^{\mathbb Gg}-\mathbf 1\pi .
\label{eq:Dsigma_PH}
\end{equation}
Consequently there are $C,N$ independent of the times such that
\begin{equation}
\frac{|D_\sigma|}{P_1(\Delta)}\le C\,(1+\Delta)^N\,
e^{-(\delta_{\mathbb G}-\gamma_S)\sum_kg_k},
\label{eq:Dsigma_PH_bound}
\end{equation}
and if $\delta_{\mathbb G}>\gamma_S$, with fixed gap fractions, the
$G$-cumulants return to the Boolean structure at every order.
\end{proposition}

\noindent Equation~\eqref{eq:Dsigma_PH} is the residual-time
representation~\eqref{eq:Dsigma_res}, with the phase in place of the residual
time. Inside a block no renewal may occur, and the phase evolves with the
killed semigroup $e^{S\ell}$; across a gap anything may happen, and the phase
evolves with $e^{\mathbb Gg}$, whose stationary part $\mathbf 1\pi$, which
factorizes, is removed by the Boolean cumulant. Each gap thus carries the
mixing remainder $Q(g)$ of the phase chain. Here $\gamma_S$ is the decay rate
of the tail of $\Psi$, and $\delta_{\mathbb G}$ is the rate at which the phase
chain forgets its initial state. A single epoch costs only
$e^{-\gamma_S\Delta}$; any coupling between blocks costs in addition
$e^{-(\delta_{\mathbb G}-\gamma_S)}$ per unit length of the gaps. The proof is
in Appendix~\ref{app:prop_phasetype}. Compared with
Proposition~\ref{prop:exp_all}, Eq.~\eqref{eq:Dsigma_PH} gives the weights in
closed form, and poles of any order are allowed, which covers the Erlang
laws.

By the determinant identity $\det(s-\mathbb G)=\det(s-S)\,[1-\hat\psi(s)]$,
when the order of the representation equals the degree of the denominator of
$\hat\psi$ (as for the hyperexponential law with distinct rates and for the
Erlang laws), $\gamma_S$ equals the decay rate $\gamma_\psi$ set by the
leading pole of $\hat\psi$, and $\delta_{\mathbb G}=\delta$. For $n=4$,
Eq.~\eqref{eq:Dsigma_PH_bound} reproduces the rate
$e^{-(\delta-\gamma_\psi)d_2}$ found above, and Eq.~\eqref{eq:Dsigma_PH}
reproduces the values of $\rho_4$ found for the hyperexponential and
hypoexponential laws. For the Erlang laws $\rho_4\to0$ for $k<4$, while for
$k\ge4$, $\delta\le\gamma_\psi$ and the bound is void, consistently with the
absence of a limit.

The crossover $c_n\to m_n$ is therefore a signature of heavy tails. It is
neither a mere consequence of a departure from the exponential law nor of long
memory as such. Hyperexponential and hypoexponential waiting times, with
decreasing and increasing hazard rates respectively, both return to the
Boolean structure. Stretched-exponential waiting times have a finite
correlation time and display the crossover. Very regular waiting times, such
as the Gamma laws with $k\ge4$, for which $\delta\le\gamma_\psi$, have no limit
at all.

\paragraph{The long-lag kernel.} For exponential tails with
$\delta>\gamma_\psi$, Propositions~\ref{prop:exp_all}
and~\ref{prop:phasetype} imply that the long-lag kernel keeps the Boolean
form~\eqref{eq:kernel_w}, $\omega=\varrho$, with $e^{-\Delta/\tau}$ replaced by
$P_1(\Delta)\simeq\kappa\,e^{-\gamma_\psi\Delta}$, in the same sense in which
the moment form holds for heavy tails~\cite{bmP1}: in the regime in which the
coefficients of the kernel can be replaced by their long-lag limits. The
corresponding master equation is Eq.~\eqref{eq:ME_w} with $\omega=\varrho$.
Exponential-tailed renewal thus keeps at long lags the Boolean measure
$\varrho$ of the Poissonian kernel, whereas heavy-tailed renewal replaces it
with $x^2p(x)$. For $\delta\le\gamma_\psi$ the coefficients need not have a
limit, and the long-lag kernel has no form of this kind.

%% ---------------------------------------------------------------------
\section{Consequences for slow dynamics\label{sec:dynamics}}
%% ---------------------------------------------------------------------

\begin{summary}
The long-lag coefficients classify the waiting-time laws, but a slow resolved
dynamics integrates the kernel over all lags, up to the scale on which the
crossover takes place, so that the choice of the closure is not implied by the
class. When the correlation time is finite, every closure becomes accurate in the slow-dynamics limit. If, in
addition, the waiting time has a finite fourth moment, the leading correction
to the second-order closure is a fourth-order term whose size is set by
$\langle\theta^4\rangle/\tau$ and whose only other waiting-time input is the index $\rho_4$
averaged over the lags with the weight $\Delta^2P_1(\Delta)$. This average equals an explicit combination of
the first four moments of the waiting time. It decides which frozen-flow
kernel, the moment-weighted or the Boolean one, captures the correction, as the
exact stationary mean of the LIMI/CAM model confirms.
\end{summary}

\paragraph{The fourth-order term in the slow-dynamics limit.} A stationary
density $P_{\rm st}$ of the master equation~\eqref{eq:ME} solves
$\mathcal L_aP_{\rm st}+\big[\int_0^\infty\mathcal G(\Delta)\,\mathrm d\Delta\big]P_{\rm st}=0$:
it depends on the kernel only through its integral over the lag. Consider a
closure that keeps the second-order kernel and replaces the effective
coefficients $c_n$, $n\ge4$, by fixed values $c_n^X$: $c_n^X=0$ for the
second-order truncation, $c_n^X=b_n$ for the Boolean form and $c_n^X=m_n$ for
the moment-weighted form~\eqref{eq:kernel_w}. Its integrated kernel differs
from the exact one, at fourth order, by
\[
\epsilon^4\int_0^\infty\mathrm d\Delta\,P_1(\Delta)\int_{0<s_2<s_3<\Delta}
\big[c_4^X-c_4(0,s_2,s_3,\Delta)\big]\,
\mathcal L_Ie^{\mathcal L_a(\Delta-s_3)}\mathcal L_Ie^{\mathcal L_a(s_3-s_2)}
\mathcal L_Ie^{\mathcal L_as_2}\mathcal L_I\;\mathrm ds_2\,\mathrm ds_3 .
\]
If the resolved dynamics is slow compared with the lags at which this
integrand is concentrated, the free propagators can be set to one, and, with
$c_4=b_4+b_2^2\rho_4$ [Eq.~\eqref{eq:rho4}], the difference becomes
\begin{equation}
\epsilon^4\,\frac{M_2}{2}\,\big[c_4^X-b_4-b_2^2\langle\rho_4\rangle\big]\,\mathcal L_I^4,
\qquad
\langle\rho_4\rangle:=\frac{2}{M_2}\int_0^\infty\!\mathrm dd_2\int_0^\infty\!\mathrm dd_1
\int_0^\infty\!\mathrm dd_3\,P_1(\Delta)\,\rho_4 ,
\label{eq:rho4_avg_def}
\end{equation}
where $\Delta=d_1+d_2+d_3$ and $M_2=\langle\theta^4\rangle/(12\tau)$ [Eq.~\eqref{eq:Mk}]. The
average $\langle\rho_4\rangle$ is the fourth-order index averaged uniformly
over the intermediate times and over the lag with the weight
$\Delta^2P_1(\Delta)$, since $\int_{0<s_2<s_3<\Delta}\mathrm ds_2\,\mathrm ds_3
=\Delta^2/2$; the integral over the outer gaps is taken first. Apart from the
factor $M_2$, it is the only property of the waiting-time law that enters the
leading correction, and it can be computed in closed form.

\begin{proposition}[Averaged fourth-order index]
\label{prop:rho4_avg}
For a stationary renewal process with $\langle\theta^4\rangle<\infty$
and $\int_0^\infty|R(t)-1/\tau|\,\mathrm dt<\infty$,
\begin{equation}
\langle\rho_4\rangle
=\frac{24\tau}{\langle\theta^4\rangle}\int_0^\infty\operatorname{Cov}\big[a(0),r(g)\big]\,\mathrm dg
=1-\frac{4\langle\theta^2\rangle\langle\theta^3\rangle}{\tau\langle\theta^4\rangle}+\frac{3\langle\theta^2\rangle^3}{\tau^2\langle\theta^4\rangle},
\label{eq:rho4_avg}
\end{equation}
where $a(0)$ is the age of the epoch that contains the time $0$ and $r(g)$ the
residual time at the later time $g$. In particular $\langle\rho_4\rangle<1$,
and $\langle\rho_4\rangle=0$ for exponential waiting times.
\end{proposition}

\noindent The condition on $R$ holds for a decreasing hazard rate, since then
$R-1/\tau\ge0$ and $\int_0^\infty(R-1/\tau)=\langle\theta^2\rangle/(2\tau^2)-1$, and for the
exponential tails of Proposition~\ref{prop:exp_all}. The proof, in
Appendix~\ref{app:rho4_avg}, rests on the observation
that integrating the no-renewal indicators of the two blocks over their spans
gives the age at the end of the first block and the residual time at the
beginning of the second, $\int_0^\infty\mathbf 1\{\text{no renewal in }[-d_1,0]\}\,\mathrm dd_1=a(0)$,
so that $\int\!\!\int D_{\{12\}\{34\}}\,\mathrm dd_1\,\mathrm dd_3
=\operatorname{Cov}[a(0),r(g)]$, with $g=d_2$. The inequality follows from
$\tau\langle\theta^3\rangle\ge\langle\theta^2\rangle^2$.

\begin{inwords}
The average $\langle\rho_4\rangle$ measures how much of the fourth-order
memory is carried by single epochs. A long epoch that covers both the time $0$
and the later time $g$ makes the age at $0$ and the residual time at $g$
positively correlated; the Boolean cumulant subtracts the contribution of
independent epochs, and what remains, integrated over the gap and normalized,
is $\langle\rho_4\rangle$. It vanishes for Poissonian renewal, in which ages and
future residual times are independent, it is close to one when long epochs
dominate the fourth moment of the waiting time, and it is negative for the
regular Gamma and hypoexponential laws, for which a long age announces an
imminent renewal.
\end{inwords}

For the reference laws, Eq.~\eqref{eq:rho4_avg} gives the values of
Table~\ref{tab:rho4_avg}. For Gamma laws of integer shape $k$,
$\langle\rho_4\rangle=-(k-1)/[(k+2)(k+3)]$; for the Pareto/Manneville
density~\eqref{eq:manneville} with $\mu>5$,
\begin{equation}
\langle\rho_4\rangle=\frac{\mu-1}{(\mu-3)^2},
\label{eq:rho4_avg_pareto}
\end{equation}
which tends to one as $\mu\to5$. For $3<\mu\le5$ the fourth moment, and with
it $M_2$, is infinite. The average then has to be taken with the weight
$\Delta^2e^{-\gamma\Delta}P_1(\Delta)$, which a dynamics of rate $\gamma$
actually applies; as $\gamma\to0$ this weight moves to lags long compared with
$T$, where $\rho_4\to1$, and the effective average tends to one.

\begin{table}[t]
\centering
\caption{The averaged fourth-order index~\eqref{eq:rho4_avg} for the
waiting-time laws of this work, and the value $\rho_{\rm eff}$ extracted from
the exact stationary mean of the LIMI/CAM model with dichotomous jumps,
$\rho_{\rm eff}=1/(1-\delta_{\rm mom}/\delta_2)$ [Eq.~\eqref{eq:limi_slow}],
at the values of $\gamma\tau$ indicated. For Pareto/Manneville waiting times
with $\mu=3.5$ the fourth moment is infinite, and $\rho_{\rm eff}\to1$.}
\label{tab:rho4_avg}
\smallskip
\begin{tabular}{lccc}
\hline
waiting-time law & $\langle\rho_4\rangle$, Eq.~\eqref{eq:rho4_avg} &
$\rho_{\rm eff}$ ($\gamma\tau=10^{-3}$) & $\rho_{\rm eff}$ ($\gamma\tau=10^{-4}$)\\
\hline
Pareto/Manneville, $\mu=3.5$ & $\to1$ & $0.983$ & $0.998$\\
Pareto/Manneville, $\mu=6$ & $5/9=0.556$ & & \\
stretched exponential, $\nu=0.3$ & $0.759$ & $0.736$ & $0.757$\\
stretched exponential, $\nu=0.4$ & $0.538$ & & \\
stretched exponential, $\nu=0.5$ & $0.349$ & & \\
stretched exponential, $\nu=0.7$ & $0.126$ & & \\
hyperexponential & $0.0248$ & $0.0250$ & $0.0248$\\
hypoexponential & $-0.0287$ & & \\
Gamma, $k=5$ & $-1/14=-0.0714$ & $-0.0714$ & \\
exponential & $0$ & & \\
\hline
\end{tabular}
\end{table}

\paragraph{The LIMI/CAM test.} In the LIMI/CAM model the slow-dynamics limit
can be taken exactly. As $\gamma\to0$ at fixed coupling ratio
$\epsilon\beta\max|\xi|/\gamma<1$, Eqs.~\eqref{eq:limi_K}
and~\eqref{eq:limi_kernels} give the following.

\begin{result}[Leading error of the closures for slow dynamics]
\label{res:limi_slow}
Let the jump law be symmetric and bounded, let the hypotheses of
Proposition~\ref{prop:rho4_avg} hold, and let
$\int_0^\infty\Delta^2|\bar c_4(\Delta)|P_1(\Delta)\,\mathrm d\Delta<\infty$. As
$\gamma\to0$ at fixed coupling ratio, the relative errors
$\delta_X:=m_X/m_{\rm st}-1$ of the closures~\eqref{eq:limi_kernels} are
\begin{equation}
\delta_X=(\epsilon\beta)^2\,\frac{\langle\theta^4\rangle}{12\,b_2\,\langle\theta^2\rangle}\,
\big[c_4^X-b_4-b_2^2\langle\rho_4\rangle\big]\,\big[1+o(1)\big],
\label{eq:limi_slow}
\end{equation}
i.e.\ $\delta_2\propto-(b_4+b_2^2\langle\rho_4\rangle)$,
$\delta_{\rm Bool}\propto-b_2^2\langle\rho_4\rangle$ and
$\delta_{\rm mom}\propto b_2^2(1-\langle\rho_4\rangle)$, with the same
positive factor.
\end{result}

\noindent\emph{Derivation.} By Eq.~\eqref{eq:limi_K},
$\delta_X=[(\tilde K_X-\tilde K)/\tilde K]\,\gamma/(\gamma-\epsilon^2\beta^2\tilde K_X)$.
Since $\epsilon\beta=O(\gamma)$ and $\tilde K\to b_2M_0$, the last factor
tends to one. The second-order terms of $\tilde K_X$ and $\tilde K$ coincide,
and the fourth-order ones differ by
$(\epsilon\beta)^2\int_0^\infty e^{-\gamma\Delta}(\Delta^2/2)
[c_4^X-\bar c_4(\Delta)]P_1(\Delta)\,\mathrm d\Delta$, which tends to
$(\epsilon\beta)^2(M_2/2)[c_4^X-b_4-b_2^2\langle\rho_4\rangle]$ by dominated
convergence. The terms of order $n\ge6$ carry
$(\epsilon\beta)^{n-2}\Delta^{n-2}e^{-\gamma\Delta}=O(\gamma^2)\,
(\gamma\Delta)^{n-4}\Delta^2e^{-\gamma\Delta}$, and their sum, integrated
against $P_1$, is $o\big((\epsilon\beta)^2M_2\big)$ by dominated convergence,
because $(\gamma\Delta)^{n-4}e^{-\gamma\Delta}\to0$ pointwise and the series
in $n$ converges at fixed coupling ratio below one. With $M_0=\langle\theta^2\rangle/(2\tau)$
and $M_2=\langle\theta^4\rangle/(12\tau)$ this gives Eq.~\eqref{eq:limi_slow}. $\square$

\medskip
Three consequences follow. First, every closure is exact in the limit,
with an error of order $(\gamma\tau)^2$ when $\langle\theta^4\rangle<\infty$: a finite
correlation time, together with a finite fourth moment, makes slow dynamics
effectively short-correlated, as expected. Second, the moment-weighted kernel
has a smaller error than the Boolean form if and only if
$\langle\rho_4\rangle>1/2$, and the Boolean form a smaller error than the
second-order truncation whenever $\langle\rho_4\rangle\ge0$. Third, the
correction is captured exactly by the moment-weighted kernel when
$\langle\rho_4\rangle\to1$, i.e.\ for power laws with $3<\mu\le5$, and by
the Boolean form when $\langle\rho_4\rangle=0$, i.e.\ for exponential waiting
times. For power laws with $2<\mu<3$ the correlation time is infinite, the
second-order closure keeps a finite error, and the moment-weighted kernel
becomes exact~\cite{bmP1}.

The dividing values are not those of the long-lag classification. For
Pareto/Manneville waiting times, Eq.~\eqref{eq:rho4_avg_pareto} exceeds $1/2$
for $\mu<4+\sqrt5\simeq6.24$; for stretched exponentials,
$\langle\rho_4\rangle$ decreases from $0.76$ at $\nu=0.3$ to $0.13$ at
$\nu=0.7$ (Table~\ref{tab:rho4_avg}), and crosses $1/2$ between $\nu=0.4$ and
$0.5$. A stretched-exponential law with $\nu=0.5$ crosses over to the moments
at long lags, and yet the Boolean form is the better closure for slow
dynamics. The weight $\Delta^2P_1(\Delta)$ has its mean at
$M_3/M_2=3\langle\theta^5\rangle/(5\langle\theta^4\rangle)$, about $14$ mean waiting times for $\nu=0.5$ and
$230$ for $\nu=0.3$; the crossover of $\rho_4$, which reaches one half at
about twenty mean waiting times for the stretched exponentials of
Fig.~\ref{fig:rho4_decr}, is still incomplete at the lags that matter in the
first case and nearly complete in the second.

\begin{figure}[t]
\centering
\includegraphics[width=\textwidth]{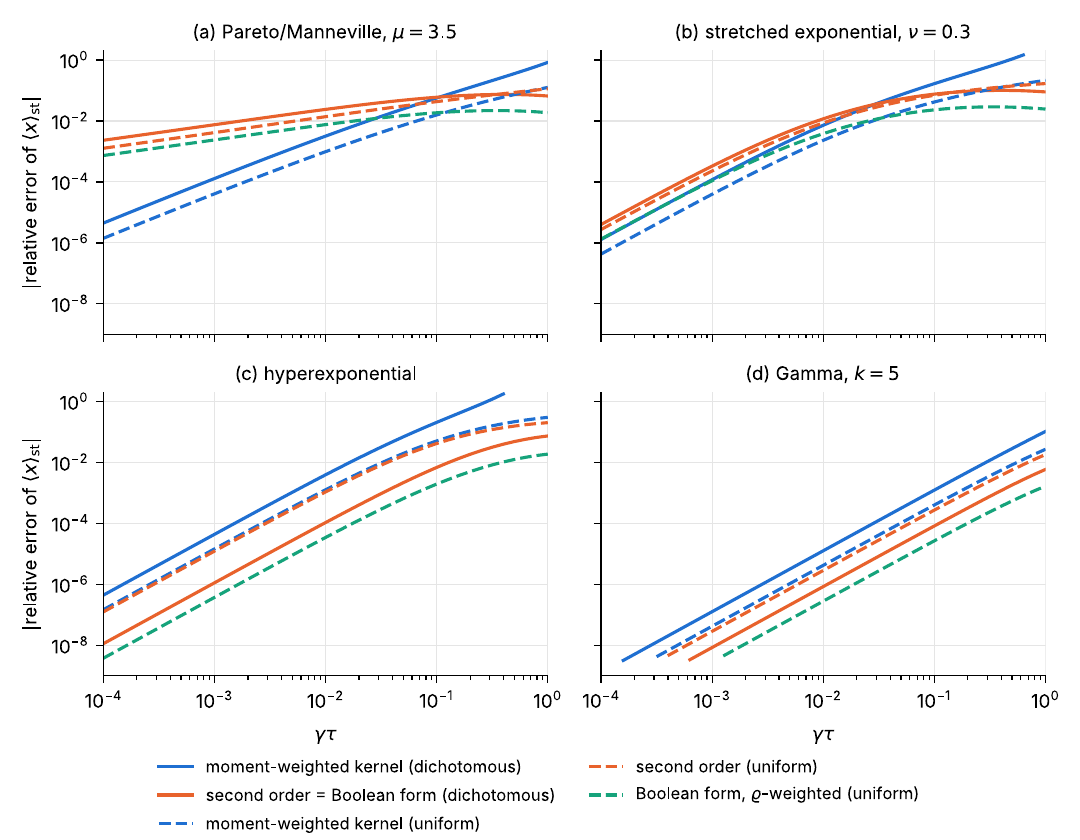}
\caption{Absolute value of the relative error of the stationary mean of the
LIMI/CAM model~\eqref{eq:limi}, with respect to the exact
result~\eqref{eq:limi_exact}, for the second-order truncation (orange), the
Boolean form (green) and the moment-weighted kernel (blue), as functions of
$\gamma\tau$, at $\epsilon\beta\max|\xi|=0.8\,\gamma$ and $\beta=1$. Solid
lines: dichotomous jumps (for which the Boolean form coincides with the
second-order truncation); dashed lines: uniform jumps. (a) Pareto/Manneville
waiting times, $\mu=3.5$; (b) stretched exponential,
Eq.~\eqref{eq:weibull}, $\nu=0.3$; (c) hyperexponential, $p=0.1$,
$\Lambda_1=0.1$, $\Lambda_2=5$; (d) Gamma, $k=5$. For slow dynamics the signs
follow Eq.~\eqref{eq:limi_slow}: the moment-weighted kernel overestimates the
mean, and for $\langle\rho_4\rangle>0$, panels (a)--(c), the other two closures
underestimate it. Values below $3\times10^{-9}$, at the level of the numerical
accuracy, are not shown.}
\label{fig:limi_classes}
\end{figure}

Figure~\ref{fig:limi_classes} shows the relative errors of the three
closures, with respect to the exact result~\eqref{eq:limi_exact}, for one law
of each class, as the dynamics is slowed down, at the coupling ratio
$\epsilon\beta\max|\xi|=0.8\,\gamma$ of Paper~I. For the power law with
$\mu=3.5$ the error of the moment-weighted kernel decreases faster than the
others, and its ratio to the error of the second-order truncation tends to
zero ($-0.13$, $-0.017$ and $-0.0019$ at $\gamma\tau=10^{-2}$, $10^{-3}$ and
$10^{-4}$, for dichotomous jumps). For the stretched exponential with
$\nu=0.3$ all the errors decrease as $(\gamma\tau)^2$, and the
moment-weighted kernel is the most accurate by a fixed factor. For the
hyperexponential law and for the Gamma law with $k=5$ the Boolean form is the
most accurate, by factors of about $30$ and $10$, respectively, with respect to
the second-order truncation for uniform jumps. Table~\ref{tab:rho4_avg} compares
the values of $\langle\rho_4\rangle$ extracted from these exact results
through Eq.~\eqref{eq:limi_slow} with Eq.~\eqref{eq:rho4_avg}. For the
hyperexponential law, Eq.~\eqref{eq:Dsigma_PH} integrated over the gaps gives
independently $\langle\rho_4\rangle=0.024831$, in agreement with
Eq.~\eqref{eq:rho4_avg}.

At faster dynamics, $\gamma\tau\gtrsim10^{-1}$, the ordering may change, and
the moment-weighted kernel can fail badly for dichotomous jumps when the
dynamics is not slow, by a factor of order one for the stretched exponential
and up to a near divergence for the hyperexponential law
(Fig.~\ref{fig:limi_classes}): it then assigns to the frozen flow at
$\xi=+\max|\xi|$, whose rate $\lambda(\xi)=0.2\gamma$ is small, a weight that the
actual statistics of the epochs do not give it. Among the closures considered
here, the Boolean form with $P_1$ in place of the Poissonian exponential is the
most robust for exponential and moderately heavy tails, and the
moment-weighted kernel is the appropriate one when the fourth moment of the
waiting time is very large or infinite.

%% ---------------------------------------------------------------------
\section{Discussion\label{sec:discussion}}
%% ---------------------------------------------------------------------

\begin{summary}
The waiting-time laws fall into classes according to two probabilistic
comparisons. The first, single epoch against two, decides whether the
long-lag coefficients reach the moments; the second, relaxation of the renewal
density against decay of a single epoch, decides whether they return to the
Boolean cumulants. The dynamical relevance of the class is measured by the
averaged index $\langle\rho_4\rangle$. For correlated amplitudes and durations
the comparisons act value by value, and the most persistent values dominate
the long-lag kernel.
\end{summary}

Table~\ref{tab:classes} collects the results. The long-lag structure of the
memory kernel is decided by two comparisons. The first asks whether a long
observation span is asymptotically more likely to be covered by one
exceptionally long epoch than by two. If it is, as for all the subexponential
laws considered here, the coefficients cross over to the moments of the jump
law, and the long-lag kernel is an average of frozen-flow kernels weighted by
$\xi^2p(\xi)$. If it is not, as for exponential tails, a second comparison
asks whether the renewal process forgets a long epoch faster than that epoch
ends. If it does, the Boolean structure of Poissonian renewal is recovered at
long lags, and the kernel is weighted by the Boolean L\'evy measure. If it
does not, as for very regular waiting times, the coefficients have no limit.
Neither comparison involves the correlation time, and neither is decided by the
hazard rate: decreasing hazard rates occur in the moment class (power laws,
stretched exponentials) and in the Boolean class (hyperexponential laws), and
the Boolean class contains increasing hazard rates too.

The correlation time matters for a different question: whether a slow
dynamics justifies a second-order closure. It does when the correlation time
is finite and, if the fourth moment of the waiting time is also finite, the
residual error is fixed by $\langle\theta^4\rangle/\tau$ and $\langle\rho_4\rangle$,
quantities that know about the tail only through the first four moments of the
waiting time. The long-lag classification tells which structure the
coefficients reach; $\langle\rho_4\rangle$ tells how much of that structure a
slow dynamics actually sees.

\begin{table}[t]
\centering
\caption{Classes of stationary renewal step noise with independent amplitudes
and durations. Long-lag $c_n$: limit of the effective coefficients at fixed
gap fractions; $\omega$: weight of the long-lag frozen-flow kernel~\eqref{eq:kernel_w};
$\langle\rho_4\rangle$: averaged index~\eqref{eq:rho4_avg}, which fixes the
leading error of the closures for slow dynamics when $\langle\theta^4\rangle<\infty$. P.~I:
Paper~I~\cite{bmP1}.}
\label{tab:classes}
\smallskip
\small
\setlength{\tabcolsep}{4pt}
\renewcommand{\arraystretch}{1.15}
\begin{tabular}{@{}>{\raggedright\arraybackslash}p{1.45in}>{\raggedright\arraybackslash}p{1.15in}cc>{\raggedright\arraybackslash}p{1.25in}>{\raggedright\arraybackslash}p{0.75in}@{}}
\hline
waiting times & long-lag $c_n$ & $\omega$ & $\langle\rho_4\rangle$ & slow dynamics & source\\
\hline
exponential & $b_n$ at all lags & $\varrho$ & $0$ & Boolean form exact & Ref.~\cite{bmCSF216}\\
power law, $2<\mu<3$ & $m_n$, rate $P_1$ & $x^2p$ & --- & 2nd order fails & P.~I\\
power law, $3<\mu\le5$ & $m_n$, rate $P_1$ & $x^2p$ & $\to1$ & moment kernel exact at leading order & P.~I, Sec.~\ref{sec:dynamics}\\
power law, $\mu>5$ & $m_n$, rate $P_1$ & $x^2p$ & $\frac{\mu-1}{(\mu-3)^2}$ & Eq.~\eqref{eq:limi_slow} & Props.~\ref{prop:rho4_asympt}, \ref{prop:rho4_avg}\\
stretched exponential & $m_n$, rate $e^{-c(\Delta/T)^\nu}$ & $x^2p$ & $(0,1)$ & Eq.~\eqref{eq:limi_slow} & Thm.~\ref{thm:sexp}, Prop.~\ref{prop:sexp}\\
exponential tail, $\delta>\gamma_\psi$ & $b_n$ & $\varrho$ & small & Eq.~\eqref{eq:limi_slow} & Props.~\ref{prop:exp_all}, \ref{prop:phasetype}\\
exponential tail, $\delta\le\gamma_\psi$ & no limit & --- & finite & Eq.~\eqref{eq:limi_slow} & Sec.~\ref{sec:exptails}\\
\hline
\end{tabular}
\end{table}

\paragraph{Relation to known results.} The first comparison is the
single-big-jump principle of subexponential
distributions~\cite{foss2013,embrechts1997}, which in physics has become a
tool for the rare events of L\'evy walks, cold atoms, disordered media and
correlated walks~\cite{vbbPRE100,wvbbPRR1,hbEPJB94}; here it acts on the
single-epoch probability of a renewal process rather than on a sum. For
stretched exponentials, the slow onset of the single-big-jump regime found
for sums~\cite{bhARXIV2026} has its counterpart in the slow growth of the
local decay rate of $1-\rho_4$ and of the sixth-order weights towards their
asymptotic values. The monotonicity of the renewal density for a decreasing
hazard rate is a classical result of renewal theory~\cite{bAP8}, and
phase-type laws are a standard tool of applied
probability~\cite{neuts1981,asmussen2003}. The exact Boolean structure for
exponential waiting times is that of Ref.~\cite{bmCSF216}, and the
decomposition, the crossover for regularly varying tails and the
moment-weighted kernel are those of Paper~I~\cite{bmP1}. The results that are
new, to our knowledge, are: the two-epoch identity for the fourth-order index
and its two-sided bounds for decreasing hazard rates; the exact prefactor of
the crossover for power laws; the residual-time representation of the
renewal weights and the all-order crossover for stretched exponentials; the
all-order return to the Boolean structure for exponential tails, for general
laws and in closed form for phase-type laws; and the closed form of the
averaged index $\langle\rho_4\rangle$, with its role in the slow-dynamics
error of the closures.

\paragraph{Correlated amplitudes and durations.} The classes of
Table~\ref{tab:classes} assume independent amplitudes and durations. In many
applications, however, the duration of an epoch depends on the value held,
and the form of the dependence must be specified case by case. In
two-state forcing the two values often have different duration laws: the on
and off times of blinking nanocrystals, the on times being often
truncated~\cite{kfhgJCP112,shbPT62}; the open and closed dwell times of ion
channels~\cite{chPRSB211}; the warm and cold phases of ENSO, El Ni\~no being
stronger but shorter-lived than La Ni\~na~\cite{oJC23}; and, in the
brain, the classes of EEG microstates, whose durations change class by
class~\cite{mkNI180}. In rainfall, the average intensity of an event
decreases with its duration~\cite{eagleson1970,kgWRR43}, and in the L\'evy
walks of cold atoms in optical lattices the velocity of an excursion is
strongly correlated with its duration~\cite{vbbPRE100,kbPRL108}. For a
joint law $q(\xi,\theta)=p(\xi)\,\psi(\theta\mid\xi)$, with conditional
survival function $\Psi(\theta\mid\xi)$ and conditional mean $\tau(\xi)$,
Paper~I shows that the exact decomposition into Boolean cumulants and renewal
weights is lost, that the one-time law of the noise becomes the
duration-weighted law $p_0(\xi)=p(\xi)\tau(\xi)/\tau$, to which the
zero-mean condition then refers, and that the single-epoch term of $C_n$
becomes $P_1(\Delta)\langle\xi^n\rangle_\Delta$, the average being taken
over $p_\Delta(\xi)\propto p(\xi)\int_\Delta^\infty\Psi(u\mid\xi)\,\mathrm du$.
The fourth-order index is then no longer a property of the renewal process
alone, but the two comparisons that define the classes still apply, value by
value, and three changes follow.

First, heavy tails select the most persistent values. With a common
power-law exponent and a value-dependent scale $T(\xi)$, $p_\Delta$ tends to
$p_\infty\propto p\,T^{\mu-1}$, and the coefficients are expected to cross
over to the moments of $p_\infty$, although the analogue of the crossover
theorem has not been proved for correlated laws~\cite{bmP1}. For stretched exponentials with a value-dependent scale,
$p_\Delta$ instead concentrates on the values with the largest $T$, so that
the long-lag kernel is dominated by their frozen flows rather than by an
average over the jump law. In the examples above, the selection favors the off
state of a nanocrystal when its on times are truncated, La Ni\~na over
El Ni\~no, and weak, long rainfall events over intense, short ones.

Second, the approach to the single-epoch form can become slow. Histories in
which a long epoch is accompanied by a short one, which cancel for independent
amplitudes and durations with $\overline\xi=0$, now contribute already to
$C_2$, at a relative order $\tau\Psi(\Delta)/\int_\Delta^\infty\Psi$. This is
$O(\tau/\Delta)$ for power laws, but for stretched exponentials it decays only
as $(T/\Delta)^{1-\nu}$, instead of the stretched-exponential rate of
Table~\ref{tab:classes}. For dichotomous jumps $\xi=2$ and $\xi=-1$ with equal
probabilities and the law~\eqref{eq:weibull} with $\nu=1/2$, $T=1$ and $T=2$,
respectively (zero stationary mean), an exact solution of the renewal
equation gives $C_2/[P_1(\Delta)\langle\xi^2\rangle_\Delta]=0.96$, $0.86$,
$0.78$ and $0.74$ at $\Delta=30$, $60$, $100$ and $300$, while
$\langle\xi^2\rangle_\Delta$ falls from $\langle\xi^2\rangle_0=2$ to $1.01$,
close to the square of the most persistent jump; a Monte Carlo simulation
agrees within its statistical errors, which are below $3\%$ up to
$\Delta=100$. Only beyond this lag does the ratio return towards
one, $0.87$ at $\Delta=1000$ and $0.93$ at $3000$, as the two-epoch
contributions decay. For the power-law example of Paper~I the same ratio
is within $1\%$ of one for $\Delta\ge30$.

Third, exponential tails and slow dynamics must be reconsidered. For
$\Psi(\theta\mid\xi)\propto e^{-\gamma(\xi)\theta}$ the marginal tail decays
at the rate $\gamma_\psi=\min_\xi\gamma(\xi)$, set by the most persistent
values, and the long-lag limit, when it exists, need not be the Boolean
structure of $p$: already at coinciding times the $G$-cumulants are the
Boolean cumulants of $p_0$. For slow dynamics, the integrals of the
fourth-order $G$-cumulant that fix $\langle\rho_4\rangle$ involve joint
moments of amplitude and duration; we expect the averaged index to be
replaced by a combination of these joint moments, so that the choice between
the two closures would depend on how amplitude and duration are correlated.

%% ---------------------------------------------------------------------
\section{Conclusions\label{sec:conclusions}}
%% ---------------------------------------------------------------------

For a system driven by renewal step noise with independent amplitudes and
durations, the coefficients of the memory kernel at long lags are selected by
the tail of the waiting-time law. Heavy tails drive them to the moments of
the jump law at all orders, power laws and stretched exponentials alike, and
the long-lag kernel becomes an average over the frozen flows weighted by
$\xi^2p(\xi)$, even when the correlation time of the noise is finite.
Exponential tails return them to the Boolean cumulants at all orders, and the
kernel keeps the Poissonian form weighted by the Boolean L\'evy measure,
provided the renewal process forgets a long epoch faster than such an epoch
ends; very regular waiting times can leave them without a limit. The crossover is
therefore a signature of heavy tails, not of long memory.

A slow dynamics, however, integrates the kernel over all lags, and the
long-lag class alone does not decide the closure. When the correlation time
and the fourth moment of the waiting time are finite, the leading error of a
closure depends on the waiting time only through its first four moments, and
which closure is better is decided by a single number, the averaged
fourth-order index, an explicit combination of these moments: when it exceeds
one half, the frozen-flow kernel weighted by the jump law is the better
closure, otherwise the Boolean one. A stretched exponential with $\nu=1/2$,
which crosses over at long lags, is thus better described by the Boolean
kernel. The two answers rest on the same fourth-order index: its long-lag
limit classifies the waiting-time laws, and its average over the lags decides
the closure. For power laws with $3<\mu\le5$, whose fourth moment is
infinite, the moment-weighted kernel captures the leading correction exactly;
for $2<\mu<3$ the correlation time is infinite, and the second-order closure
fails however slow the dynamics.

The same single-epoch mechanism controls other properties of the driven
system, which will be presented separately and on which the results above do
not depend: the relaxation of the driven variable and its aging when the noise
starts with the system; its stationary density, including the support, the
singularities and the tails; and the statistics of strong events. A full treatment of correlated amplitudes and
durations, for which Section~\ref{sec:discussion} indicates the main changes,
and the aging regime $1<\mu<2$, in which no stationary state exists, are
natural extensions of the present framework.

%% ---------------------------------------------------------------------
\section*{CRediT authorship contribution statement}
\textbf{M.~Bianucci:} Conceptualization, Methodology, Formal analysis,
Software, Writing -- original draft. \textbf{R.~Mannella:} Validation,
Writing -- review \& editing.
\section*{Declaration of competing interest}
The authors declare that they have no known competing financial interests or
personal relationships that could have appeared to influence the work
reported in this paper.

\section*{Declaration of generative AI and AI-assisted technologies in the writing process}
During the preparation of this work the authors used Claude (Anthropic) in
order to assist with language editing and the organization of the text, and
to check derivations and numerical calculations. After using this tool, the
authors reviewed and edited the content as needed and take full
responsibility for the content of the publication.

\section*{Data availability}
The codes used for all the calculations and figures of this work are
available from the corresponding author upon reasonable request.

\section*{Acknowledgments}
This research did not receive
any specific grant from funding agencies in the public, commercial, or
not-for-profit sectors.

\appendix
\section{Proofs\label{app:proofs}}

\subsection{Decreasing hazard rate\label{app:dfr}}

\begin{lemma}[Renewal density for a decreasing hazard rate]
\label{lem:dfr}
Let $\lambda_\psi=\psi/\Psi$ be non-increasing, with $\lambda_\psi(0)<\infty$, and
$\tau<\infty$. Then:
\begin{enumerate}[label=(\roman*)]
\item $R$ is non-increasing, and $R(t)\ge1/\tau$ for every $t>0$;
\item for every $t>0$, the bound~\eqref{eq:dfr_bound} holds;
\item $\Psi(t)\le\tau\,\lambda_\psi(t)\,P_1(t)$ for every $t\ge0$;
\item if, moreover, $\Psi(\theta)=\theta^{-(\mu-1)}L(\theta)$ is regularly
varying, with $\mu>2$, or $\mu=2$ and $\tau<\infty$, then
$R(t)-1/\tau\sim P_1(t)/\tau$ as $t\to\infty$.
\end{enumerate}
\end{lemma}

\begin{proof}
(i) Let $a(t)$ be the age at time $t$ of the renewal process started with a
renewal at $t=0$, i.e.\ the time elapsed since the last renewal, with
$a(t)=t$ if there is none in $(0,t]$. It is a Markov process that grows at
unit rate and jumps to zero at rate $\lambda_\psi(a)$. Its law has an atom
$\Psi(t)$ at $a=t$ and density $R(t-a)\Psi(a)$ for $0<a<t$, so that
$\mathbb E[\lambda_\psi(a(t))]=\psi(t)+\int_0^tR(t-a)\psi(a)\,\mathrm da=R(t)$: the
renewal density is the mean hazard rate. Two copies started at ages
$a\le a'$ can be coupled so that their order is preserved: both grow at unit
rate and, since $\lambda_\psi(a)\ge\lambda_\psi(a')$, the jumps of the older copy can be
taken as a thinning of those of the younger one, a jump of the older copy
resetting both to zero. The age process is therefore stochastically monotone,
and since $a(s)\ge0$, the age at time $t+s$ of the process started at age
zero, which is the age at time $t$ of the process started at $a(s)$, is
stochastically larger than $a(t)$. Hence $a(t)$ is stochastically
non-decreasing in $t$, and $R(t)=\mathbb E[\lambda_\psi(a(t))]$ is non-increasing.
As $t\to\infty$, $a(t)$ converges in law to the stationary age, of density
$f_e$, and is stochastically smaller than it, so that
$R(t)\ge\int_0^\infty f_e\lambda_\psi=\tau^{-1}\int_0^\infty\psi=1/\tau$.

(ii) Decomposing on the last renewal before $t$,
$\Psi(t)+\int_0^tR(u)\Psi(t-u)\,\mathrm du=1$, while
$\tau^{-1}\int_0^t\Psi=1-P_1(t)$. Subtracting, $R_c:=R-1/\tau$ obeys the exact
identity
\begin{equation}
\int_0^tR_c(u)\,\Psi(t-u)\,\mathrm du=P_1(t)-\Psi(t) .
\label{eq:dPsi_identity}
\end{equation}
By (i), $R_c\ge0$ and $R_c(u)\ge R_c(t)$ for $u\le t$, so that the left-hand side
is at least $R_c(t)\int_0^t\Psi=\tau\,R_c(t)\,[1-P_1(t)]$.

(iii) $\Psi(t+s)/\Psi(t)=\exp[-\int_t^{t+s}\lambda_\psi]\ge e^{-\lambda_\psi(t)s}$;
integrating over $s>0$ gives $\tau P_1(t)\ge\Psi(t)/\lambda_\psi(t)$.

(iv) The upper bound follows from Eq.~\eqref{eq:dfr_bound}, since $P_1\to0$.
For the lower bound, fix $0<\eta<1$ and split the integral in
Eq.~\eqref{eq:dPsi_identity} at $u=(1-\eta)t$. The first part is at most
$\Psi(\eta t)\int_0^tR_c$, the second at most
$R_c((1-\eta)t)\int_0^{\eta t}\Psi\le\tau\,R_c((1-\eta)t)$. By
Eq.~\eqref{eq:dfr_bound} and the boundedness of $R$,
$\int_0^tR_c\le C\big(1+\int_0^tP_1\big)=o(t)$, because $P_1(t)\to0$; and by
Karamata's theorem~\cite{bgtRV27} $\Psi(\eta t)=O\big(P_1(t)/t\big)$. Hence
$\tau\,R_c((1-\eta)t)\ge P_1(t)[1-o(1)]$, i.e.\
$\liminf_{s\to\infty}\tau R_c(s)/P_1(s)\ge(1-\eta)^{\mu-2}$, and $\eta\to0$
completes the proof.
\end{proof}

\noindent Statement (i) is a classical result of renewal
theory~\cite{bAP8}; we give the coupling argument because it is short and
because the law of the age obtained in it is used again in
Appendix~\ref{app:exp_all}. Numerically,
$\tau[R(t)-1/\tau]/P_1(t)=1.041$, $1.004$ and $1.0014$ at $t=10$, $100$ and
$300\,T$ for Eq.~\eqref{eq:manneville} with $\mu=5/2$, and $0.722$, $0.947$
and $0.981$ for $\mu=7/2$, in agreement with (iv). For
Eq.~\eqref{eq:weibull} it is $0.58$, $0.46$ and $0.56$ at $t=10$, $30$ and
$300\,T$ for $\nu=0.4$, and $0.12$ and $0.15$ at $t=10$ and $30\,T$ for
$\nu=0.7$. In all cases $R$ is non-increasing and the
bound~\eqref{eq:dfr_bound} holds at every computed lag.

\begin{proof}[Proof of Corollary~\ref{cor:dfr}]
The bound on $R$: for $t\ge1$ use Eq.~\eqref{eq:dfr_bound} with
$1-P_1(t)\ge1-P_1(1)>0$; for $t<1$, $0\le R_c(t)\le\psi(0)$ and
$P_1(t)\ge P_1(1)$. The bounds on $\rho_4$: $\Xi\ge0$ because $R_c\ge0$. In the
inner integral of $\Xi$, with $x=t_4-u$,
$\int_u^{t_3}R_c(u'-u)\Psi(t_4-u')\,\mathrm du'
=\int_0^{x-d_3}R_c(y)\Psi(x-y)\,\mathrm dy\le P_1(x)-\Psi(x)$ by
Eq.~\eqref{eq:dPsi_identity} and $R_c\ge0$. Hence $\Xi\le\int_{t_2}^{t_3}
f_e(u-t_1)P_1(t_4-u)\,\mathrm du=\mathcal T-P_1(t_3-t_1)P_1(d_3)$, which gives
the upper bound and the first lower bound in Eq.~\eqref{eq:rho4_dfr_bounds}.
The time reversal of a stationary renewal process is a stationary renewal
process with the same $\psi$, so $\rho_4$ is invariant under
$(d_1,d_2,d_3)\to(d_3,d_2,d_1)$; applied to the mirrored times, the same
bound gives the second lower bound.
\end{proof}

\subsection{Proof of Proposition~\ref{prop:residual} and Theorem~\ref{thm:sexp}\label{app:thm_sexp}}

\begin{proof}[Proof of Proposition~\ref{prop:residual}]
Let $s_k:=t_{\min B_k}$ and $e_k:=t_{\max B_k}$. (i) Since
$\chi_k=\mathbf 1_{E_{B_k}}=\mathbf 1_{\{r(s_k)>\ell_k\}}$ and, on this event,
$r(e_k)=r(s_k)-\ell_k$, the Markov property of the stationary residual-time
process gives
$\mathbb E[\chi_a\cdots\chi_b]=\langle f_e,\mathcal M_{\ell_a}\mathcal U_{g_a}
\mathcal M_{\ell_{a+1}}\cdots\mathcal U_{g_{b-1}}\mathcal M_{\ell_b}\mathbf 1\rangle$
for every family of consecutive blocks $B_a,\dots,B_b$. Here $\mathcal U_g$
is the transition operator of $r$ over a time $g$: if $r>g$ no renewal occurs
and $r$ decreases by $g$; if $r\le g$ a renewal occurs after a time $r$, and
the residual time at the end of the gap has density $K_{g-r}$, whose first
term corresponds to no further renewal and whose second term to a last
renewal at $u\in(0,g-r]$. (ii) Write
$\mathcal U_g\varphi=\langle f_e,\varphi\rangle\mathbf 1+\mathcal Q_g\varphi$
at every gap and expand. A term $\langle f_e,\cdot\rangle\mathbf 1$ splits the
product into two products of the same form, each starting from $f_e$. Hence
$\mathbb E[\chi_1\cdots\chi_p]=\sum_{\zeta\in\mathcal I(p)}\prod_{Z\in\zeta}K_Z$,
where $K_Z$ is the product over the blocks of $Z$ with $\mathcal Q$ at its
internal gaps, and the same relation holds for every family of consecutive
blocks. This is the Boolean moment--cumulant relation; since its inversion is
unique, $D_\sigma=b(\chi_1,\dots,\chi_p)=K_{1_p}$, which is
Eq.~\eqref{eq:Dsigma_res}. (iii) Since
$\int_0^t\tau^{-1}\psi(t-u+r')\,\mathrm du=\tau^{-1}[\Psi(r')-\Psi(t+r')]$,
\[
K_t(r')-f_e(r')=\psi(t+r')-\frac{\Psi(t+r')}{\tau}
+\int_0^t\Big(R(u)-\frac1\tau\Big)\psi(t-u+r')\,\mathrm du ,
\]
and writing $\langle f_e,\varphi\rangle\mathbf 1=(\mathbf 1_{r\le g}+\mathbf
1_{r>g})\langle f_e,\varphi\rangle$ in $\mathcal Q_g\varphi$ gives
Eq.~\eqref{eq:Jg}. Finally,
$\mathcal M_{\ell_1}\mathcal S_{g_1}\mathcal M_{\ell_2}\cdots\mathcal M_{\ell_p}\mathbf 1$
is the indicator of $r>\Delta$, whose average over $f_e$ is $P_1(\Delta)$.
\end{proof}

\begin{proof}[Proof of Theorem~\ref{thm:sexp}]
Take $T=1$. (i) \emph{Bounds on the factors.} By Eq.~\eqref{eq:Psi_sexp} and
$\Psi\le1$ there are constants $C,K'$ such that $\Psi(x)\le
\phi(x):=C(1+x)^{K'}e^{-x^\nu}$ for all $x\ge0$. Integrating, and enlarging
$C$ and $K'$, also $\tau P_1(x)=\int_x^\infty\Psi\le\phi(x)$. Since $\psi$ is
eventually non-increasing, $\psi(x)\le\int_{x-1}^x\psi\le\Psi(x-1)$ for large
$x$, and $(x-1)^\nu\ge x^\nu-1$, so that $\psi\le\phi$ as well. Since $\psi$ is
bounded and eventually non-increasing, $R$ is bounded~\cite{bmP1}, and the
hypothesis on $R$ gives $|R-1/\tau|\le\phi$. Conversely,
$P_1(x)\ge\tau^{-1}\Psi(x+1)$, and since $(x+1)^\nu\le x^\nu+1$ there is $c>0$
with $P_1(x)\ge c\,(1+x)^{-K'}e^{-x^\nu}$ for all $x\ge0$.

(ii) \emph{Structure of the terms.} Insert $\mathcal Q_g=\mathcal S_g+\mathcal J_g$
in Eq.~\eqref{eq:Dsigma_res}, split $\mathcal J_g$ into the four terms of
Eq.~\eqref{eq:Jg}, labelled (a)--(d) in order, and expand. Then
$D_\sigma-P_1(\Delta)$ is a sum of at most $5^{p-1}-1$ terms, each containing
at least one of (a)--(d). Follow the residual time from $t_1$ to $t_n$. In a
gap with $\mathcal S_g$ the current epoch continues. In a gap with (a) it
covers the gap, and the chain restarts from $f_e$ at the beginning of the
next block; we call this point a junction. In a gap with (b) or (c) the
current epoch ends at a junction in the gap, where a new epoch starts, with
density $\psi$ or $-\Psi/\tau$; in (d) the new epoch starts at a second
junction in the same gap, and the piece between the two junctions carries
the factor $R-1/\tau$. Integrating over the residual times, each term becomes,
up to its sign, an integral over the junction points, at most two in each
gap, of a product of factors, one for each piece of $[t_1,t_n]$ between
consecutive junctions. The factor of a piece covered by an epoch is the
density of that epoch at the end of the piece ($f_e$, $\psi$ or $\Psi/\tau$),
or, for the last piece and for a piece that ends at a junction of type (a),
the corresponding survival function ($P_1$, $\Psi$ or $P_1$); the piece
between the two junctions of case (d) carries $R-1/\tau$. Each
factor is therefore bounded by $\phi(x)/\min(1,\tau)$, with $x$ the length of
its piece. There are $m\le2p-1$ pieces, their lengths $x_0,\dots,x_{m-1}$ add
up to $\Delta$, and, since the junctions lie in the gaps, the first piece
contains the first block and the last piece the last block:
$\ell_1\le x_0\le\Delta-\ell_p$.

(iii) \emph{Estimate.} By the subadditivity of $x^\nu$,
$\sum_ix_i^\nu\ge x_0^\nu+(\Delta-x_0)^\nu\ge\Delta^\nu(1+h_\sigma)$, the last
step because $x\mapsto x^\nu+(\Delta-x)^\nu$ is concave and therefore minimal
at an end point of $[\ell_1,\Delta-\ell_p]$. Hence each product of factors is
at most $[C/\min(1,\tau)]^m(1+\Delta)^{K'm}e^{-\Delta^\nu(1+h_\sigma)}$. The
integration runs over at most $2(p-1)$ junction points, each in an interval
of length at most $\Delta$, so that
$|D_\sigma-P_1(\Delta)|\le C_1(1+\Delta)^{N_1}e^{-\Delta^\nu(1+h_\sigma)}$, with
$C_1$ and $N_1$ depending only on $p$ and $\psi$. Dividing by the lower bound
on $P_1(\Delta)$ gives Eq.~\eqref{eq:thm_sexp}. The statements on $c_n$ and on
the $G$-cumulants follow from Eq.~\eqref{eq:c_n} and
$\sum_\sigma\prod_Bb_{|B|}=m_n$.
\end{proof}

\subsection{Proof of Propositions~\ref{prop:rho4_asympt} and~\ref{prop:rho4_rv}\label{app:rho4}}

We start from the exact identity~\eqref{eq:rho4_identity},
$1-\rho_4=(\mathcal T-\Xi)/P_1(\Delta)$, and write $\varepsilon_\Delta:=T/\Delta$,
$t_2-t_1=a_1\Delta$, $t_3-t_1=(1-a_3)\Delta$, and $u-t_1=y\Delta$,
$u'-t_1=y'\Delta$ for the integration variables. For the Manneville
density~\eqref{eq:manneville}, $\tau=T/(\mu-2)$ and
\begin{equation}
P_1(z\Delta)=\varepsilon_\Delta^{\mu-2}(z+\varepsilon_\Delta)^{2-\mu},\qquad
\Delta\,f_e(z\Delta)=(\mu-2)\,\varepsilon_\Delta^{\mu-2}(z+\varepsilon_\Delta)^{1-\mu},\qquad
\Psi(z\Delta)=\varepsilon_\Delta^{\mu-1}(z+\varepsilon_\Delta)^{1-\mu}.
\label{eq:app_scaling}
\end{equation}

\paragraph{The term $\mathcal T$.} Inserting Eq.~\eqref{eq:app_scaling} into the
definition of $\mathcal T$ gives the exact result
$\mathcal T/P_1(\Delta)=\varepsilon_\Delta^{\mu-2}\,g(\varepsilon_\Delta)$, with
\[
g(\varepsilon_\Delta):=(1+\varepsilon_\Delta)^{\mu-2}\Big[\big((1-a_3+\varepsilon_\Delta)(a_3+\varepsilon_\Delta)\big)^{2-\mu}
+(\mu-2)\int_{a_1}^{1-a_3}(y+\varepsilon_\Delta)^{1-\mu}(1-y+\varepsilon_\Delta)^{2-\mu}\,\mathrm dy\Big].
\]
Since $a_1,a_3>0$, the integrand is a smooth function of $\varepsilon_\Delta$,
uniformly for $y\in[a_1,1-a_3]$. Hence
$g(\varepsilon_\Delta)=g(0)+O(\varepsilon_\Delta)$, with
\[
g(0)=\big(a_3(1-a_3)\big)^{2-\mu}
+(\mu-2)\int_{a_1}^{1-a_3}y^{1-\mu}(1-y)^{2-\mu}\,\mathrm dy .
\]
Let $F(a):=\big(a(1-a)\big)^{2-\mu}$, so that
$F'(z)=(\mu-2)\big(z(1-z)\big)^{1-\mu}(2z-1)$. Split the integral in $g(0)$ at
$y=1/2$ and set $y=1-z$ in the second part. Since
$z^{2-\mu}(1-z)^{1-\mu}-z^{1-\mu}(1-z)^{2-\mu}=\big(z(1-z)\big)^{1-\mu}(2z-1)$,
\[
(\mu-2)\int_{1/2}^{1-a_3}y^{1-\mu}(1-y)^{2-\mu}\,\mathrm dy
=(\mu-2)\int_{a_3}^{1/2}z^{1-\mu}(1-z)^{2-\mu}\,\mathrm dz
+\int_{a_3}^{1/2}F'(z)\,\mathrm dz ,
\]
and the last integral is $F(1/2)-F(a_3)=2^{2\mu-4}-F(a_3)$. The term
$F(a_3)$ cancels the first term of $g(0)$, and
\[
g(0)=2^{2\mu-4}+(\mu-2)\Big[\int_{a_1}^{1/2}+\int_{a_3}^{1/2}\Big]
z^{1-\mu}(1-z)^{2-\mu}\,\mathrm dz=H_\mu(a_1)+H_\mu(a_3),
\]
with the constant $2^{2\mu-4}$ split equally between the two terms. For
$\mu=5/2$ the integral is elementary, since
$\int z^{-3/2}(1-z)^{-1/2}\mathrm dz=-2\sqrt{(1-z)/z}$, and
$H_{5/2}(a)=\sqrt{(1-a)/a}$. For $a\to0$ the integral is dominated by its
lower limit, and $H_\mu(a)\simeq a^{2-\mu}$.

\paragraph{The junction term.} The $\delta$ part of $\Xi$ is, by
Eq.~\eqref{eq:app_scaling},
\[
\Xi_\delta:=\int_{t_2}^{t_3}\mathrm du\,f_e(u-t_1)\,\Psi(t_4-u)
=(\mu-2)\,\varepsilon_\Delta^{2\mu-3}\int_{a_1}^{1-a_3}(y+\varepsilon_\Delta)^{1-\mu}(1-y+\varepsilon_\Delta)^{1-\mu}\,\mathrm dy
=O\big(\varepsilon_\Delta^{2\mu-3}\big),
\]
i.e.\ $O(\varepsilon_\Delta)$ relative to the leading term
$\mathcal T=O(\varepsilon_\Delta^{2\mu-4})$.

\paragraph{The renewal-density term.} The Manneville density has the
decreasing hazard rate $(\mu-1)/(\theta+T)$, and by Corollary~\ref{cor:dfr}
$|R(t)-1/\tau|\le(C/\tau)P_1(t)$ for all $t$. With Eq.~\eqref{eq:app_scaling}
and $(C/\tau)P_1\big((y'-y)\Delta\big)\,\mathrm du'
=C(\mu-2)\,\varepsilon_\Delta^{\mu-3}(y'-y+\varepsilon_\Delta)^{2-\mu}\,\mathrm dy'$,
\begin{align*}
|\Xi_R|&\le C(\mu-2)^2\,\varepsilon_\Delta^{3\mu-6}
\int_{a_1}^{1-a_3}\!\mathrm dy\,(y+\varepsilon_\Delta)^{1-\mu}
\int_y^{1-a_3}\!\mathrm dy'\,(y'-y+\varepsilon_\Delta)^{2-\mu}(1-y'+\varepsilon_\Delta)^{1-\mu}\\
&\le C(\mu-2)^2\,(a_1a_3)^{1-\mu}\,\varepsilon_\Delta^{3\mu-6}\,J(\varepsilon_\Delta),
\end{align*}
with $J(\varepsilon_\Delta):=\int_0^1(z+\varepsilon_\Delta)^{2-\mu}\mathrm dz$.
This is $O(1)$ for $\mu<3$, $O(\ln(1/\varepsilon_\Delta))$ for $\mu=3$ and
$O(\varepsilon_\Delta^{3-\mu})$ for $\mu>3$. Hence $\Xi_R$ is
$O(\varepsilon_\Delta^{\mu-2})$, $O(\varepsilon_\Delta\ln(1/\varepsilon_\Delta))$
and $O(\varepsilon_\Delta)$, respectively, relative to $\mathcal T$.
Collecting the three contributions gives Eq.~\eqref{eq:g_closed}. The dominant
correction comes from the long-range part of $R-1/\tau$ for $\mu<3$. For
$\mu>3$, $R-1/\tau$ is integrable, $\Xi_R$ is of the same order as
$\Xi_\delta$, and all three terms contribute at relative order
$\varepsilon_\Delta$; for $\mu=7/2$ and gap fractions $(1/4,1/2,1/4)$,
$\Xi_R/\Xi_\delta=2.01$ at $\Delta=10^3\,T$.

\paragraph{General regularly varying tails.} Under the hypotheses of
Proposition~\ref{prop:rho4_rv}, $P_1$ is regularly varying with index
$-(\mu-2)$ and $\Delta f_e(y\Delta)/P_1(\Delta)\to(\mu-2)y^{1-\mu}$, both
uniformly on compact sets of $(0,1]$ by the uniform convergence
theorem~\cite{bgtRV27}. Hence
$\mathcal T=P_1(\Delta)^2\,g(0)\,[1+o(1)]=P_1(\Delta)^2[H_\mu(a_1)+H_\mu(a_3)][1+o(1)]$,
with the same $g(0)$ as above. Since $f_e$ and $\Psi$ are non-increasing, the
junction term is at most $P_1(a_1\Delta)\Psi(a_3\Delta)$, and, by
Corollary~\ref{cor:dfr}, the renewal-density term is at most
$C\,\Delta f_e(a_1\Delta)\,\Psi(a_3\Delta)\,\big[1+\int_0^\Delta P_1\big]$. Since
$\Delta f_e(a_1\Delta)$ and $\Delta\Psi(a_3\Delta)$ are $O(P_1(\Delta))$ and
$\int_0^\Delta P_1=o(\Delta)$, both are $o(P_1(\Delta)^2)$, which gives
Eq.~\eqref{eq:rho4_rv}.

\subsection{Proof of Proposition~\ref{prop:exp_all}\label{app:exp_all}}

The residual-time representation of Proposition~\ref{prop:residual} has an
equivalent form in terms of the age. Let $\mathcal K_\ell$ and $\mathcal V_g$
act on bounded functions of the age $b\ge0$ as
\[
(\mathcal K_\ell\varphi)(b):=\frac{\Psi(b+\ell)}{\Psi(b)}\,\varphi(b+\ell),
\qquad
(\mathcal V_g\varphi)(b):=\mathbb E\big[\varphi(a(g))\,\big|\,a(0)=b\big],
\]
the evolution over a block of span $\ell$, in which no renewal may occur, and
the free evolution over a gap. The stationary age has density $f_e$. With
$\mathcal Q^{\rm a}_g:=\mathcal V_g-\mathbf 1\langle f_e,\cdot\rangle$, the
argument of the proof of Proposition~\ref{prop:residual}, with the age in
place of the residual time, gives
\begin{equation}
D_\sigma=\big\langle f_e,\ \mathcal K_{\ell_1}\mathcal Q^{\rm a}_{g_1}\mathcal K_{\ell_2}
\cdots\mathcal Q^{\rm a}_{g_{p-1}}\mathcal K_{\ell_p}\mathbf 1\big\rangle .
\label{eq:Dsigma_age}
\end{equation}

\begin{proof}[Proof of Proposition~\ref{prop:exp_all}]
Let $X$ be the space of bounded functions $\varphi$ on $[0,\infty)$ with a
limit $\varphi_\infty$ at infinity and finite norm
$\|\varphi\|:=\sup_b|\varphi(b)|+\sup_be^{\eta b}|\varphi(b)-\varphi_\infty|$.
Constants $C$ depend only on $\psi$. By Eq.~\eqref{eq:exp_tail_hyp},
$c_b:=Ke^{-\gamma_\psi b}/\Psi(b)$ is bounded and $c_b=1+O(e^{-\eta b})$, and
$P_1(\Delta)\ge c\,e^{-\gamma_\psi\Delta}$.

\emph{Step 1: blocks.} Since
$\Psi(b+\ell)/\Psi(b)=e^{-\gamma_\psi\ell}[1+O(e^{-\eta b})]$ uniformly in
$\ell$, $\mathcal K_\ell$ maps $X$ into $X$, with
$(\mathcal K_\ell\varphi)_\infty=e^{-\gamma_\psi\ell}\varphi_\infty$ and
$\|\mathcal K_\ell\varphi\|\le Ce^{-\gamma_\psi\ell}\|\varphi\|$.

\emph{Step 2: relaxation after a renewal.} Let
$h_\varphi(t):=\mathbb E[\varphi(a(t))\,|\,a(0)=0]-\langle f_e,\varphi\rangle$.
From the law of $a(t)$ given in the proof of Lemma~\ref{lem:dfr}, with
$R_c=R-1/\tau$,
\[
h_\varphi(t)=\Psi(t)\varphi(t)-\frac1\tau\int_t^\infty\Psi\varphi
+\int_0^tR_c(y)\,(\Psi\varphi)(t-y)\,\mathrm dy .
\]
Write $\Psi\varphi=K\varphi_\infty e^{-\gamma_\psi x}+r(x)$, with
$|r(x)|\le C\|\varphi\|e^{-(\gamma_\psi+\eta)x}$. The terms proportional to
$K\varphi_\infty e^{-\gamma_\psi t}$ add up to
$K\varphi_\infty e^{-\gamma_\psi t}\big[1-1/(\gamma_\psi\tau)+S_0\big]$, with
$S_0:=\int_0^\infty R_c(y)e^{\gamma_\psi y}\,\mathrm dy$. This integral is the
value at $s=-\gamma_\psi$ of $\hat R_c(s)$, which is analytic for
$\operatorname{Re}s>-\delta'$ and equals $1/[1-\hat\psi(s)]-1-1/(\tau s)$ for
$\operatorname{Re}s>0$. By Eq.~\eqref{eq:exp_tail_hyp},
$\hat\psi(s)=\gamma_\psi K/(s+\gamma_\psi)+\chi(s)$, with $\chi$ analytic for
$\operatorname{Re}s>-\gamma_\psi-\eta$, so that $1/[1-\hat\psi(s)]$ is
analytic at $s=-\gamma_\psi$, where it vanishes with derivative
$-1/(\gamma_\psi K)$. By analytic continuation, $S_0=1/(\gamma_\psi\tau)-1$.
The terms of order $e^{-\gamma_\psi t}$ therefore cancel, and the remainders
give
\begin{equation}
|h_\varphi(t)|\le C(1+t)\,e^{-\delta_*t}\,\|\varphi\| .
\label{eq:h_bound}
\end{equation}
Moreover the Laplace transform of $h_\varphi$ at $s=-\gamma_\psi$, which
converges by Eq.~\eqref{eq:h_bound}, is
\begin{equation}
H_\varphi:=\int_0^\infty e^{\gamma_\psi t}h_\varphi(t)\,\mathrm dt
=\frac{\langle f_e,\varphi\rangle-\varphi_\infty}{\gamma_\psi} .
\label{eq:H_value}
\end{equation}
Indeed, for $\operatorname{Re}s>0$ the transform of
$\mathbb E[\varphi(a(t))|a(0)=0]$ is $\widehat{\Psi\varphi}(s)/[1-\hat\psi(s)]$,
with $\widehat{\Psi\varphi}(s)=K\varphi_\infty/(s+\gamma_\psi)+\hat r(s)$ and
$\hat r$ analytic for $\operatorname{Re}s>-\gamma_\psi-\eta$; the product
tends to $-\varphi_\infty/\gamma_\psi$ at $s=-\gamma_\psi$. Since
$\hat h_\varphi$ is analytic for $\operatorname{Re}s>-\delta_*$,
Eq.~\eqref{eq:H_value} follows by analytic continuation.

\emph{Step 3: gaps.} Decomposing on the first renewal after the start of the
gap,
\[
(\mathcal Q^{\rm a}_g\varphi)(b)=\frac{\Psi(b+g)}{\Psi(b)}
\big[\varphi(b+g)-\langle f_e,\varphi\rangle\big]
+\int_0^g\frac{\psi(b+s)}{\Psi(b)}\,h_\varphi(g-s)\,\mathrm ds .
\]
Insert $\Psi(b+g)/\Psi(b)=c_be^{-\gamma_\psi g}[1+O(e^{-\eta(b+g)})]$,
$\psi(b+s)/\Psi(b)=c_b\gamma_\psi e^{-\gamma_\psi s}[1+O(e^{-\eta(b+s)})]$
and $\varphi(b+g)=\varphi_\infty+O(e^{-\eta(b+g)})\|\varphi\|$, and write
$\int_0^ge^{-\gamma_\psi s}h_\varphi(g-s)\,\mathrm ds
=e^{-\gamma_\psi g}\big[H_\varphi-\int_g^\infty e^{\gamma_\psi t}h_\varphi(t)\,\mathrm dt\big]$.
The terms of order $e^{-\gamma_\psi g}$ add up to
$c_be^{-\gamma_\psi g}\big[\varphi_\infty-\langle f_e,\varphi\rangle
+\gamma_\psi H_\varphi\big]$, which vanishes by Eq.~\eqref{eq:H_value}, and by
Eq.~\eqref{eq:h_bound} all the others are bounded by
$C(1+g)^2e^{-\delta_*g}\|\varphi\|$:
\begin{equation}
\sup_b\big|(\mathcal Q^{\rm a}_g\varphi)(b)\big|\le C(1+g)^2e^{-\delta_*g}\,\|\varphi\| .
\label{eq:Q_sup}
\end{equation}
The bound holds in the norm of $X$ as well. After the cancellation,
\[
(\mathcal Q^{\rm a}_g\varphi)(b)=-c_b\gamma_\psi e^{-\gamma_\psi g}
\int_g^\infty e^{\gamma_\psi t}h_\varphi(t)\,\mathrm dt+w_b ,
\]
where $w_b$ collects the terms that contain $O(e^{-\eta(b+g)})$ or
$O(e^{-\eta(b+s)})$. Since $\delta_*\le\gamma_\psi+\eta$,
$|w_b|\le Ce^{-\eta b}(1+g)^2e^{-\delta_*g}\|\varphi\|$. As $c_b-1=O(e^{-\eta b})$,
$\mathcal Q^{\rm a}_g\varphi\in X$, with limit
$-\gamma_\psi e^{-\gamma_\psi g}\int_g^\infty e^{\gamma_\psi t}h_\varphi\,\mathrm dt$,
and
\begin{equation}
\|\mathcal Q^{\rm a}_g\varphi\|\le C(1+g)^2e^{-\delta_*g}\,\|\varphi\| .
\label{eq:Q_norm}
\end{equation}
The terms of order $e^{-\gamma_\psi g}$, in which the initial epoch crosses the
whole gap, cancel for every initial age $b$, because they carry the common
factor $c_b$.

\emph{Step 4: the chain.} Let
$\varphi_1:=\mathcal Q^{\rm a}_{g_1}\mathcal K_{\ell_2}\cdots
\mathcal Q^{\rm a}_{g_{p-1}}\mathcal K_{\ell_p}\mathbf 1$. By Steps 1 and 3,
$\|\varphi_1\|\le C_p(1+\Delta)^{2p-2}e^{-\gamma_\psi(\ell_2+\dots+\ell_p)}
e^{-\delta_*(g_1+\dots+g_{p-1})}$. In Eq.~\eqref{eq:Dsigma_age},
$|\langle f_e,\mathcal K_{\ell_1}\varphi_1\rangle|\le P_1(\ell_1)\sup|\varphi_1|
\le Ce^{-\gamma_\psi\ell_1}\|\varphi_1\|$, and since
$\sum_k\ell_k+\sum_kg_k=\Delta$,
\[
|D_\sigma|\le C_p(1+\Delta)^{2p-2}\,e^{-\gamma_\psi\Delta}\,
e^{-(\delta_*-\gamma_\psi)\sum_kg_k} .
\]
Dividing by $P_1(\Delta)\ge ce^{-\gamma_\psi\Delta}$ gives
Eq.~\eqref{eq:exp_all_bound}. Finally, every $\sigma\ne1_n$ without singleton
blocks has $\sum_kg_k\ge\min_id_i$, and the statement on the $G$-cumulants
follows from Eq.~\eqref{eq:c_n}.
\end{proof}

\noindent For the law $\Psi(\theta)=e^{-\theta}\big(1+e^{-\theta^2}\big)/2$
of Section~\ref{sec:exptails}, for which $\delta_*=\delta=1.71567$, a direct
numerical evaluation of Eq.~\eqref{eq:Dsigma_age} reproduces, with two blocks,
the values of $\rho_4$ given there, and with three blocks of unit span gives
$D_\sigma/P_1(\Delta)=0.130\,e^{-(\delta-\gamma_\psi)(g_1+g_2)}$, within $0.3\%$,
for $g_1,g_2$ between $1$ and $6$: both gaps contribute to the decay, as in
Eq.~\eqref{eq:exp_all_bound}.

\noindent For phase-type laws whose slowest exit rate is a simple eigenvalue
of $S$, Eq.~\eqref{eq:exp_tail_hyp} holds and the hypothesis on the renewal
density holds for every $\delta'<\delta_{\mathbb G}$, since
$R(t)=\alpha\,e^{\mathbb Gt}(-S\mathbf 1)$.

\subsection{Proof of Proposition~\ref{prop:phasetype}\label{app:prop_phasetype}}

\begin{proof}
(i) The phase $J(t)$ is a stationary Markov chain with generator $\mathbb G$; a
renewal is a transition through the exit vector $-S\mathbf 1$, and
$e^{St}$ is the semigroup of $J$ killed at renewals. With
$\chi_k=\mathbf 1_{E_{B_k}}$, the Markov property gives
$\mathbb E[\chi_1\cdots\chi_p]=\pi e^{S\ell_1}e^{\mathbb Gg_1}e^{S\ell_2}\cdots
e^{S\ell_p}\mathbf 1$, and the same formula, starting from $\pi$, for every
family of consecutive blocks. (ii) Write $e^{\mathbb Gg_k}=\mathbf 1\pi+Q(g_k)$ at
every junction and expand. A factor $\mathbf 1\pi$ splits the product into two
products of the same form, each starting from $\pi$. Hence
$\mathbb E[\chi_1\cdots\chi_p]=\sum_{\zeta\in\mathcal I(p)}\prod_{Z\in\zeta}K_Z$,
where $K_Z$ is the product over the blocks of $Z$ with $Q$ at all its internal
junctions, and the same relation holds for every family of consecutive blocks.
This is the Boolean moment--cumulant relation; since its inversion is unique,
$D_\sigma=b(\chi_1,\dots,\chi_p)=K_{1_p}$, which is
Eq.~\eqref{eq:Dsigma_PH}. (iii) By the Jordan form,
$\|e^{St}\|\le C(1+t)^{m}e^{-\gamma_S t}$ and, since $0$ is a simple eigenvalue of
$\mathbb G$ and $Q(g)=e^{\mathbb Gg}(I-\mathbf 1\pi)$,
$\|Q(g)\|\le C(1+g)^{m'}e^{-\delta_{\mathbb G} g}$. Since $S$ has non-negative off-diagonal
entries, $e^{S\Delta}\ge0$ entrywise, so that
$P_1(\Delta)=\pi e^{S\Delta}\mathbf 1\ge\min_i\pi_i\,\max_{ij}
(e^{S\Delta})_{ij}\ge c\,\|e^{S\Delta}\|\ge c\,e^{-\gamma_S\Delta}$, the last
step because the norm bounds the spectral radius. With
$\sum_k\ell_k+\sum_kg_k=\Delta$ this gives Eq.~\eqref{eq:Dsigma_PH_bound}.
\end{proof}

\subsection{Proof of Proposition~\ref{prop:rho4_avg}\label{app:rho4_avg}}

\begin{proof}
(i) By Eq.~\eqref{eq:rho4}, $P_1(\Delta)\rho_4=D_{\{12\}\{34\}}
=\operatorname{Cov}(\chi_1,\chi_2)$, with $\chi_1$ and $\chi_2$ the indicators
of no renewal in $[t_1,t_2]$ and in $[t_3,t_4]$. Place $t_2=0$ and
$t_3=g=d_2$. Then $\int_0^\infty\chi_1\,\mathrm dd_1=a(0)$, the age at $0$, and
$\int_0^\infty\chi_2\,\mathrm dd_3=r(g)$, the residual time at $g$. Since
$\langle\theta^4\rangle<\infty$, $a(0)$ and $r(g)$ have finite second moments, and by
Fubini's theorem the inner integrals in Eq.~\eqref{eq:rho4_avg_def} give
$M_2\langle\rho_4\rangle=2\int_0^\infty
\operatorname{Cov}[a(0),r(g)]\,\mathrm dg$, which with $M_2=\langle\theta^4\rangle/(12\tau)$ is
the first form of Eq.~\eqref{eq:rho4_avg}, provided the integral over $g$
converges; this is shown in (ii).

(ii) In the stationary regime the epoch that contains the time $0$ has the
length-biased density $\theta\psi(\theta)/\tau$, and $0$ is uniformly
distributed in it: $a(0)=U\tilde\theta$ and $r_0:=r(0)=(1-U)\tilde\theta$,
with $U$ uniform on $(0,1)$ and independent of $\tilde\theta$, and
$\langle\tilde\theta^k\rangle=\langle\theta^{k+1}\rangle/\tau$. For $g<r_0$,
$r(g)=r_0-g$. For $g\ge r_0$ a renewal occurs at $r_0$, and $r(g)$ is the
residual time at the time $g-r_0$ of a process started with a renewal,
independent of $a(0)$ and $r_0$; let $\phi_r(t)$ denote its mean, and
$\bar r:=\langle r\rangle=\langle\theta^2\rangle/(2\tau)$ the stationary mean. The mean residual
time after a renewal obeys the renewal equation $\phi_r=\tau P_1+\psi*\phi_r$,
since $\tau P_1(t)=\langle(\theta-t)_+\rangle$, so that
$\phi_r=\tau P_1+\tau R*P_1$ and
\[
\phi_r(t)-\bar r=\tau P_1(t)-\int_t^\infty P_1+\tau\int_0^t\Big(R(t-u)-\frac1\tau\Big)P_1(u)\,\mathrm du ,
\]
which is integrable, because $\langle\theta^3\rangle<\infty$ and $R-1/\tau$ and $P_1$ are
integrable. The contribution of $g<r_0$ is bounded by
$\langle a(0)(r_0+\bar r)\mathbf 1\{r_0>g\}\rangle$, which is integrable in $g$
since $\langle\theta^4\rangle<\infty$. Hence
\[
\int_0^\infty\operatorname{Cov}[a(0),r(g)]\,\mathrm dg
=\Big\langle a(0)\Big(\frac{r_0^2}2-r_0\bar r\Big)\Big\rangle
+\langle a(0)\rangle\,I_r,
\qquad I_r:=\int_0^\infty[\phi_r(t)-\bar r]\,\mathrm dt .
\]
From $\hat\phi_r=\tau\hat P_1/(1-\hat\psi)$, with
$\tau\hat P_1(s)=\langle\theta^2\rangle/2-s\langle\theta^3\rangle/6+o(s)$ and
$1-\hat\psi(s)=s\tau-s^2\langle\theta^2\rangle/2+o(s^2)$,
$\hat\phi_r(s)=\bar r/s+\langle\theta^2\rangle^2/(4\tau^2)-\langle\theta^3\rangle/(6\tau)+o(1)$ as $s\to0$, and
therefore $I_r=\langle\theta^2\rangle^2/(4\tau^2)-\langle\theta^3\rangle/(6\tau)$. With
$\langle U(1-U)^2\rangle=1/12$ and $\langle U(1-U)\rangle=1/6$,
\[
\int_0^\infty\operatorname{Cov}[a(0),r(g)]\,\mathrm dg
=\frac{\langle\theta^4\rangle}{24\tau}-\frac{\langle\theta^2\rangle\langle\theta^3\rangle}{12\tau^2}
+\frac{\langle\theta^2\rangle}{2\tau}\Big(\frac{\langle\theta^2\rangle^2}{4\tau^2}-\frac{\langle\theta^3\rangle}{6\tau}\Big)
=\frac{\langle\theta^4\rangle}{24\tau}-\frac{\langle\theta^2\rangle\langle\theta^3\rangle}{6\tau^2}+\frac{\langle\theta^2\rangle^3}{8\tau^3},
\]
which gives the second form of Eq.~\eqref{eq:rho4_avg}.

(iii) By the Cauchy--Schwarz inequality, $\langle\theta^2\rangle^2\le\tau\langle\theta^3\rangle$, so that
\[
\frac{4\langle\theta^2\rangle\langle\theta^3\rangle}{\tau\langle\theta^4\rangle}-\frac{3\langle\theta^2\rangle^3}{\tau^2\langle\theta^4\rangle}\ge\frac{\langle\theta^2\rangle\langle\theta^3\rangle}{\tau\langle\theta^4\rangle}>0
\]
and $\langle\rho_4\rangle<1$. For exponential waiting times $\langle\theta^k\rangle=k!\,\tau^k$,
and $\langle\rho_4\rangle=1-2+1=0$.
\end{proof}

\noindent For the Gamma law of integer shape $k$ and unit mean,
$\langle\theta^n\rangle=(k+n-1)!/[(k-1)!\,k^n]$, and Eq.~\eqref{eq:rho4_avg} gives
$\langle\rho_4\rangle=-(k-1)/[(k+2)(k+3)]$. For the Pareto/Manneville law,
$\langle\theta^n\rangle=n!\,T^n\,\Gamma(\mu-1-n)/\Gamma(\mu-1)$ for $n<\mu-1$, and it gives
Eq.~\eqref{eq:rho4_avg_pareto}.

%% ---------------------------------------------------------------------
\section{Numerical methods\label{app:numerics}}

All the calculations use statistically independent jump amplitudes and
waiting times, except those for correlated amplitudes and durations in
Section~\ref{sec:discussion}. There, the mean value $m(s)$ of the noise at a
time $s$ after a renewal solves $m=A+\psi*m$, with
$A(s)=\int\xi\,p(\xi)\Psi(s\mid\xi)\,\mathrm d\xi$ and
$\psi=\int p(\xi)\,\psi(\cdot\mid\xi)\,\mathrm d\xi$ the marginal waiting-time
density, and
\[
C_2(\Delta)=\frac1\tau\int p(\xi)\Big[\xi^2\!\int_\Delta^\infty\Psi(u\mid\xi)\,\mathrm du
+\xi\!\int_0^\Delta\Psi(r\mid\xi)\,m(\Delta-r)\,\mathrm dr\Big]\mathrm d\xi .
\]
Since $m=(\delta+R)*A$, with $R$ the renewal density of the marginal law, since
$R-1/\tau=z*(\delta+R)$, with $z$ defined below, and since
$\int_0^\infty A=0$ by the zero-mean condition, $m$ also solves
\[
m(s)=A(s)-\frac1\tau\int_s^\infty A(u)\,\mathrm du+(z*m)(s),
\]
whose kernel has zero integral. This equation is solved with the trapezoidal
rule and direct sums, which give $m$ with relative accuracy up to $s=3000$, and
the ratios quoted in Section~\ref{sec:discussion} change by less than
$10^{-5}$ between the steps $0.05$ and $0.0125$. The equation $m=A+\psi*m$,
solved in the same way, gives the same ratios up to $\Delta=300$, but at
longer lags its discretization error, which is not damped, dominates $C_2$. The Monte
Carlo check samples $2\times10^8$ stationary trajectories: the first value
with probability $p(\xi)\tau(\xi)/\tau$, its residual duration from the
density $\Psi(\cdot\mid\xi)/\tau(\xi)$, then independent pairs $(\xi,\theta)$.

\paragraph{Renewal density.} On the grid $t_k=kh$ the renewal equation
$R=\psi+\psi*R$ is discretized with the trapezoidal rule,
\begin{equation}
R_k=\psi_k+h\Big[\sum_{j=1}^{k-1}\psi_{k-j}R_j
+\tfrac12\big(\psi_kR_0+\psi_0R_k\big)\Big],\qquad R_0=\psi_0 ,
\label{eq:app_volterra}
\end{equation}
with $\psi_k=\psi(t_k)$, and solved for $R_k$ step by step. To avoid the
$O(N^2)$ cost of the convolution sums, the grid is split recursively in two
halves; once the first half is solved, its contribution to the sums of the
second half is computed in a single FFT convolution. Two solutions, with
steps $h$ and $h/2$, are combined by Richardson extrapolation,
$R=(4R_{h/2}-R_h)/3$. With $h=0.01\,T$ the scheme reproduces $R\equiv1/\tau$
for Poissonian input to $4\times10^{-7}$ for $t\le220\,T$. Beyond, the error
grows as $t^2$, to $4\times10^{-5}$ at $t=2200\,T$, because the trapezoidal
rule conserves the normalization of $\psi$ only up to $O(h^2)$. When
$R-1/\tau$ is needed at long times, or with relative rather than absolute
accuracy, $R_c:=R-1/\tau$ is obtained from
\[
R_c=\psi-\frac{2\Psi}{\tau}+\frac{P_1}{\tau}+z*R_c,\qquad z:=\psi-\frac{\Psi}{\tau},
\]
which follows from the renewal equation, since $R_c=z*(\delta+R)=z+z*R$ and
$\int_0^tz=P_1(t)-\Psi(t)$, but has a kernel of zero integral, so that discretization and rounding errors are not
carried over long times. It is discretized in the same way, with direct sums,
and the solutions with steps $h$ and $h/2$ are combined by Richardson
extrapolation.

\paragraph{Fourth-order weights.} The index $\rho_4$ is computed from the
identity~\eqref{eq:rho4_identity}, which is free of the cancellation between
$A_{\{12\}\{34\}}$ and $P_1(d_1)P_1(d_3)$. The outer integral over
$u\in(t_2,t_3)$ is evaluated with a $1500$-point Gauss--Legendre rule, and the
inner integral of $R-1/\tau$ by the trapezoidal rule on the grid. On Poissonian
input the resulting $\rho_4$ vanishes to $10^{-6}$. For
Eq.~\eqref{eq:weibull}, halving $h$ changes $\rho_4$ by less than
$5\times10^{-3}$ (relative) up to $\Delta=1024\,T$ for $\nu=0.4$ and
$\Delta=128\,T$ for $\nu=0.7$. For the exponential tails of
Section~\ref{sec:exptails}, with gap fractions $(1/4,1/2,1/4)$, it gives:
for the hyperexponential law ($\gamma_\psi=0.1$, $\delta=0.59$),
$\rho_4=0.078$ at $\Delta=2$, $6.0\times10^{-5}$ at $\Delta=32$,
$2.4\times10^{-8}$ at $\Delta=64$ and $9.3\times10^{-12}$ at $\Delta=96$, a
decay rate $0.245=(\delta-\gamma_\psi)a_2$; for the hypoexponential law
($\hat\psi=2/[(s+1)(s+2)]$, $\delta=3$), $\rho_4<0$, decaying at the rate
$1.0=(\delta-\gamma_\psi)a_2$, down to $-3.6\times10^{-8}$ at $\Delta=16$. For
Gamma laws with unit mean, whose nonzero roots of $\hat\psi(s)=1$ are
$s=k(e^{-2\pi\mathrm ij/k}-1)$, Eq.~\eqref{eq:Dsigma_PH} gives
$\rho_4=-1.1\times10^{-7}$ ($k=2$) and $1.8\times10^{-5}$ ($k=3$, with a sign
that oscillates because of the complex roots) at $\Delta=16$; $\rho_4=3.1$ at
$\Delta=14$ for $k=4$, and $|\rho_4|\simeq5\times10^5$ at $\Delta=14$ for
$k=5$. For the non-phase-type law of Section~\ref{sec:exptails}, the
nonzero roots of $\hat\psi(s)=1$ were found from the closed form
$\hat\psi(s)=\tfrac12\big[(1+s)^{-1}+1-s\,I(1+s)\big]$, with
$I(b)=\tfrac{\sqrt\pi}2e^{b^2/4}\operatorname{erfc}(b/2)$, and $R_c$ was computed
as above with $h=0.004$ and $0.002$; the measured decay rate of $R_c$ is
$1.7157$.

\paragraph{Weights from the residual-time representation.} The sixth-order
weights of Section~\ref{sec:sexp} are computed from
Eq.~\eqref{eq:Dsigma_res}, with $\mathcal Q_g=\mathcal S_g+\mathcal J_g$. The
term with $\mathcal S_g$ at every gap is $P_1(\Delta)$, and the remaining
terms, which make up $D_\sigma-P_1(\Delta)$, are evaluated directly, so that
the independent-epoch products never appear. For two and three blocks they
reduce to integrals over the residual time at the end of each block, which
are evaluated by the trapezoidal rule on the grid of the renewal density,
with all convolutions computed as direct sums and $R_c$ computed as above. With
$h=0.01\,T$ the method reproduces the fourth-order values of the previous
paragraph to six digits for $\nu=0.4$, the three-block weight obtained by
direct Boolean inversion of the joint no-renewal probabilities to $10^{-5}$ at
moderate lags, and the time-reversal symmetry of stationary renewal, under
which the weight of a partition equals that of the mirrored partition, to
$10^{-7}$.

\paragraph{Monte Carlo of $\rho_4$.} Stationary renewal trajectories
($3\times10^5$ per point) were generated by drawing the first renewal from
$f_e$, and the four-time statistics were computed directly, with block error
bars.

\paragraph{Stationary mean of the LIMI/CAM model.} The Laplace transforms
$\hat\Psi(z)$ and $\hat P_1(z)=(\tau z)^{-1}\int_0^\infty\Psi(x)\,
[1-e^{-zx}]\,\mathrm dx$, the latter written so as to avoid cancellations at
small $z$, are computed with $24$-point Gauss--Legendre rules on $520$
logarithmically spaced panels between $10^{-7}$ and $10^{12}$ (in units of
$T$ or of $\tau$), for all the required arguments at once. Uniform jumps are
averaged with a $64$-point Gauss--Legendre rule, and their Boolean L\'evy
density with a $3000$-point rule in the variable $u=\operatorname{artanh}x$,
in which it is smooth; the mass of $\varrho$ and $b_4$ are reproduced to
$10^{-13}$. Equation~\eqref{eq:limi_exact} reproduces the stationary means of
Paper~I. The resulting relative errors are accurate down to about
$3\times10^{-9}$.
%\bibliography{P2_references}
%\bibliography{BiblioCentrale}
 \newcommand{\noop}[1]{}

\end{document}